\documentclass{aa}  

\usepackage{graphicx}
\usepackage{txfonts}
\usepackage{lipsum}
\usepackage{subcaption}         
\usepackage{lscape}             
\usepackage{placeins} 
                                
\usepackage{lastpage}
\usepackage[english]{babel}
\usepackage{amsmath}
\usepackage{booktabs}
\usepackage[colorlinks=true, allcolors=blue]{hyperref}

\begin{document}
   \title{Do intervening clusters significantly enhance the millilensing probability for distant compact radio sources?}

 	\authorrunning{C. Sidiropoulos et al. }
	   \titlerunning{Millilensing by intervening galaxy clusters} 

%
%
%

    \author{C.~Sidiropoulos\inst{1,2}\corrauth{csidiropoulos@physics.uoc.gr}
          \and
          N.~Loudas\inst{3}\email{loudas@princeton.edu}
          \and
          V.~Pavlidou\inst{1,2}\email{pavlidou@physics.uoc.gr}
          \and
          C.~Casadio\inst{2}\email{ccasadio@ia.forth.gr}
          \and
          D.~Blinov\inst{2}\email{blinov@ia.forth.gr}
          }

   \institute{Department of Physics \& Institute of Theoretical and Computational Physics, University of Crete, GR-70013, Heraklion, Greece
          \and
          Institute of Astrophysics, Foundation for Research and Technology-Hellas, Vasilika Vouton, GR-70013 Heraklion, Greece
          \and
          Department of Astrophysical Sciences, Princeton University, 4 Ivy Lane, Princeton, NJ 08544, USA
          }

      \date{Received date / Accepted date}

 
  \abstract
    {Dark matter models differ significantly in their predictions for the abundance and internal structure of low-mass halos. Gravitational millilensing of compact radio sources probes these halos via image splittings on milliarcsecond scales. The extent to which intervening galaxy clusters enhance the probability of millilensing is not known.} 
   {We quantify the millilensing probability for the 4968 compact radio sources in the SMILE survey, including the contribution of subhalos in intervening galaxy clusters, and test its sensitivity to the dark matter model and the internal subhalo density profile.}
   {We extend a semi-analytical field-halo model to account for the effect of subhalos in foreground galaxy clusters on the millilensing probability of background sources. To determine what fraction of a halo's mass acts as a lens, we consider two prescriptions for the concentration--mass relation in cold dark matter (CDM), labelled CDM~A and CDM~B, and a third prescription for core-collapsed self-interacting dark matter (SIDM) halos. For the cluster subhalos, we additionally test a baryon-influenced, simulation-calibrated density profile within CDM, retaining the same field-halo prescription. Of these sources, 1080 lie behind foreground galaxy clusters.}
   {For the full source sample, the expected millilens counts are $\simeq 1.6\times10^{-3}$, $\simeq 2.3$, and $\simeq 12$ for CDM~A, CDM~B with NFW subhalos, and core-collapsed SIDM, respectively. The field contribution drives most of the difference between models. Among the 1080 cluster-matched sources, including cluster subhalos increases the expected counts by $3.0$--$6.6\%$. With the baryon-influenced subhalo profile, clusters can dominate the small absolute lensing optical depths along some low-redshift sight lines.}
   {Intervening clusters modify but do not dominate the millilensing probability, so a field-only baseline suffices for survey-level forecasts. The predicted cluster contribution depends strongly on the assumed subhalo density profile and is largest in the fully core-collapsed SIDM scenario.}


   \maketitle
\nolinenumbers

\section{Introduction}
Despite the successes of the standard $\Lambda$ cold dark matter ($\Lambda$CDM) model on large scales
\citep{Perlmutter1999, Tegmark2004, Cyburt2016, Planck2020}, several
small-scale challenges persist, including the so-called `cusp-core'
problem \citep{deBlok2010, PontzenGovernato2012}, the
`missing-satellites' problem \citep{Klypin1999, Moore1999}, and the
`too-big-to-fail' problem
\citep{BoylanKolchin2011TBTF, BoylanKolchin2012TBTF}. Baryonic
processes may alleviate some of these tensions, though their
effectiveness remains a subject of ongoing debate
\citep{BullockBoylanKolchin2017ARAA, Perivolaropoulos2022}.

To address these challenges, several alternatives to the CDM paradigm have been proposed. Among the most
prominent ones are warm dark matter
\citep[WDM;][]{Viel2005, Lovell2012} and self-interacting dark matter
\citep[SIDM;][]{Spergel2000}. WDM models involve lighter, keV-scale
particles whose thermal velocities suppress the formation of low-mass
halos via free-streaming effects in the early Universe, providing a tentative solution to the problem of excessive
subhalo abundance predicted by standard CDM simulations
\citep{Bode2001}. In contrast, SIDM models incorporate elastic
scattering interactions among dark matter particles, typically
characterized by cross-sections on the order of $1\,{\rm cm^2/g}$.
These interactions redistribute energy within halos, producing cored
density profiles or, in the late gravothermal phase, dense collapsed
cores \citep{Spergel2000, Tulin2018, Zeng2022,Yang2021}. The
two scenarios thus affect small-scale structure in complementary, but distinct
ways: WDM suppresses the abundance of low-mass halos, whereas SIDM
modifies their internal density profiles
\citep{Lovell2020a, Yang2021}.

\begin{figure*}[!ht]
    \centering
    \includegraphics[width=0.75\linewidth]{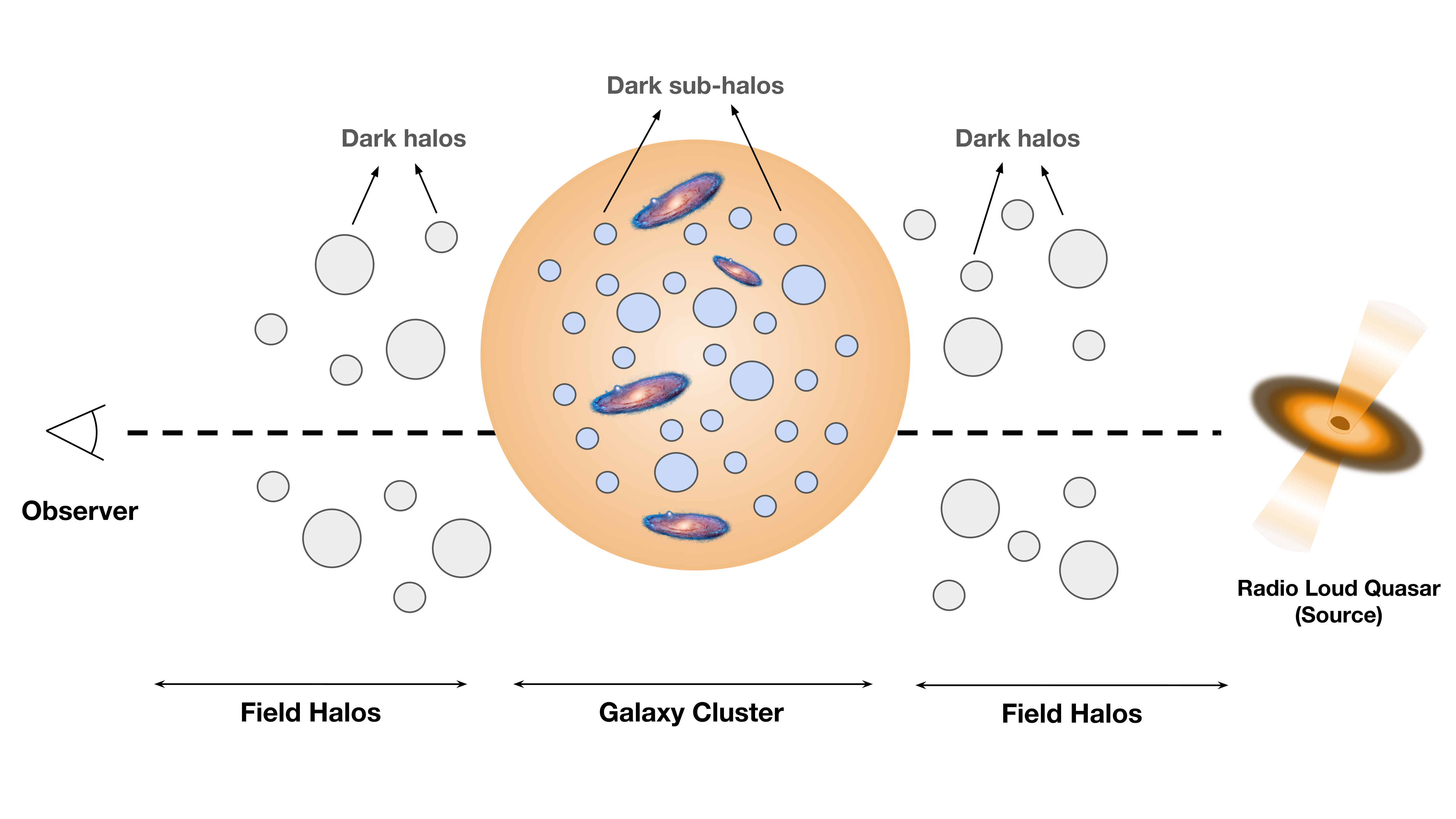}
    \caption{Schematic representation of the lensing configuration. A compact radio-loud quasar is observed through a line of sight intersecting both field halos and a foreground galaxy cluster. The cluster environment contributes additional substructure (subhalos), potentially enhancing the millilensing optical depth compared to the field-only scenario.}
    \label{fig:FCF.jpg}
\end{figure*}

One of the most powerful tools for detecting and characterizing low-mass halos is gravitational lensing. In strong lensing systems,
the gravitational potential of a massive foreground object can
produce multiple images, arcs, or rings of a background source. The resulting image configuration depends
on the lens mass distribution and the lens--source geometry
\citep{Narayan1996, Bartelmann2010}.

Here we focus on gravitational millilensing, in which sufficiently
compact halos produce multiple images of a background source
with angular separations on milliarcsecond (mas) scales.
This provides a way to probe low-mass halos through their own
lensing signatures, with effective lens masses in the range
$10^6$--$10^9\,M_\odot$. These lenses can be either halos in the field or subhalos embedded within larger structures. Resolving these images requires
high-angular-resolution imaging, making radio Very Long Baseline Interferometry (VLBI) particularly well suited to their detection. The Search for MIlli-LEnses
(SMILE) project \citep{Casadio2021, Poetzl2025} is designed to search for such millilens events. SMILE is sensitive both to subhalos and to field low-mass halos along the line of sight of background sources.

Galaxy clusters, the most massive virialized structures in the
Universe \citep{Press1974, LaceyCole1993, Springel2005}, retain a
large population of bound subhalos spanning galactic to sub-galactic
scales and are therefore valuable laboratories for probing dark
matter substructure. The elevated number density of subhalos within
clusters may enhance the probability of millilensing along sight
lines that intersect them, potentially increasing the sensitivity to
differences in subhalo abundance and internal structure
\citep{Meneghetti2020}.

In this work, we build upon and extend the formalism introduced by
\citet{Loudas2022}, which models the probability of gravitational
millilensing by low-mass dark matter halos in the field. We introduce an explicit contribution from subhalos (halos within a larger halo) embedded in intervening galaxy clusters, calculated along the physical path traversed by the light ray through each cluster and summed over all clusters intersected by a given sight line (see Fig.~\ref{fig:FCF.jpg}).

The internal density profiles of cluster subhalos determine
their ability to produce millilensing. Baryonic modifications
of these profiles \citep{Heinze2024} therefore motivate examining
how robust the predicted cluster enhancement is to the assumed
lens structure.

We aim to assess whether the enhanced subhalo abundance in
galaxy clusters produces a measurable increase in the millilensing
probability. We examine which source–cluster configurations make
this contribution relevant and how strongly it depends on the
assumed dark matter model and subhalo density profile. We cross-match the SMILE sample with a galaxy-cluster catalogue
constructed from the DESI Legacy Imaging Surveys \citep{Wen2024}. For the matched
sources, we evaluate the additional millilensing contribution from
subhalos in the foreground clusters.

The paper is organized as follows. In Sect.~\ref{sec:data}, we present the SMILE source
sample and the cluster cross-matching procedure. In Sect.~\ref{sec:methodology}, we
describe the calculation of the field and cluster optical depths, the
dark matter models, and the alternative cluster-subhalo profile
treatment. The results are presented in Sect.~\ref{sec:results}, and their implications are
discussed in Sect.~\ref{sec:discussion}.


\section{Data}

\label{sec:data}

\begin{figure}
    \centering
    \includegraphics[width=\columnwidth]{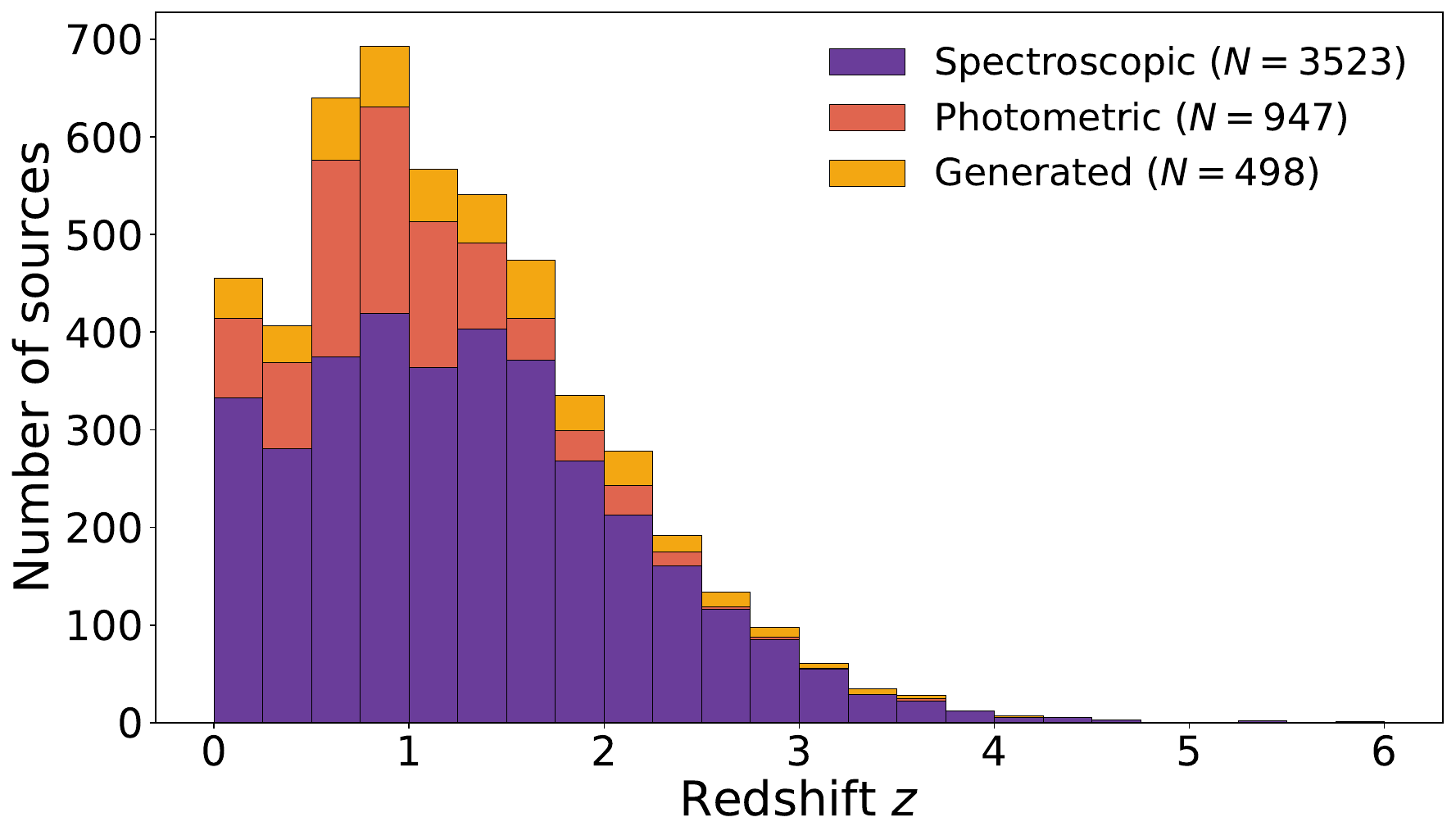}
    \caption{Redshift distribution of the full SMILE sample
    ($N = 4968$), shown as stacked counts: spectroscopic (3523) and
    photometric (947) measurements, plus KDE-generated redshifts for
    the 498 sources without reliable measurements
    (Sect.~\ref{sec:data}).}
    \label{fig:zcomp}
\end{figure}

We use the source sample of the Search for MIlli-LEnses (SMILE)
project \citep{Casadio2021,Poetzl2025}. This sample is a subset
of the Cosmic Lens All-Sky Survey
(CLASS; \citealt{Myers2003,Browne2003}). The original CLASS catalogue
contains 11\,685 flat-spectrum radio sources selected from the 5\,GHz
GB6 catalogue \citep{Gregory1996} and the 1.4\,GHz NVSS catalogue \citep{Condon1998}. The SMILE sample comprises 4968 CLASS sources with
total flux density $S_{8\,{\rm GHz}}\geq50$\,mJy, measured in VLA
follow-up observations at 8\,GHz.
Redshift estimates are available for 4470 sources, including 3523
spectroscopic and 947 photometric redshifts, compiled from publicly available catalogues including OCARS
\citep{Malkin2018}, SDSS DR18 \citep{Almeida2023}, Milliquas v8
\citep{Flesch2023}, PS1-STRM \citep{Beck2021}, the DESI Legacy Imaging
Surveys DR8 and DR10 \citep{Dey2019}, DESI DR1 \citep{DESI2026}, the
LAMOST Quasar Survey DR1--DR12 \citep{Ai2016, Dong2018, Yao2019,
Jin2023, Lyu2026}, QZO \citep{Nakoneczny2025}, and CatGlobe
\citep{Fu2025}, with additional checks in SIMBAD \citep{Wenger2000} and
NED \citep{Helou1991}. For the remaining 498 sources, comprising 491 objects
without a catalogued redshift and seven with negative values, we
generate redshifts by sampling from a kernel density estimate of the
measured redshift distribution, restricted to the observed redshift
range. These generated redshifts are used only in the field-halo
calculation. Figure~\ref{fig:zcomp}
shows the composition and redshift distribution of the full sample.

\subsection{Cross-matching with galaxy clusters}
\label{sec:crossmatch}

\begin{figure}
    \centering
    \includegraphics[width=\columnwidth]{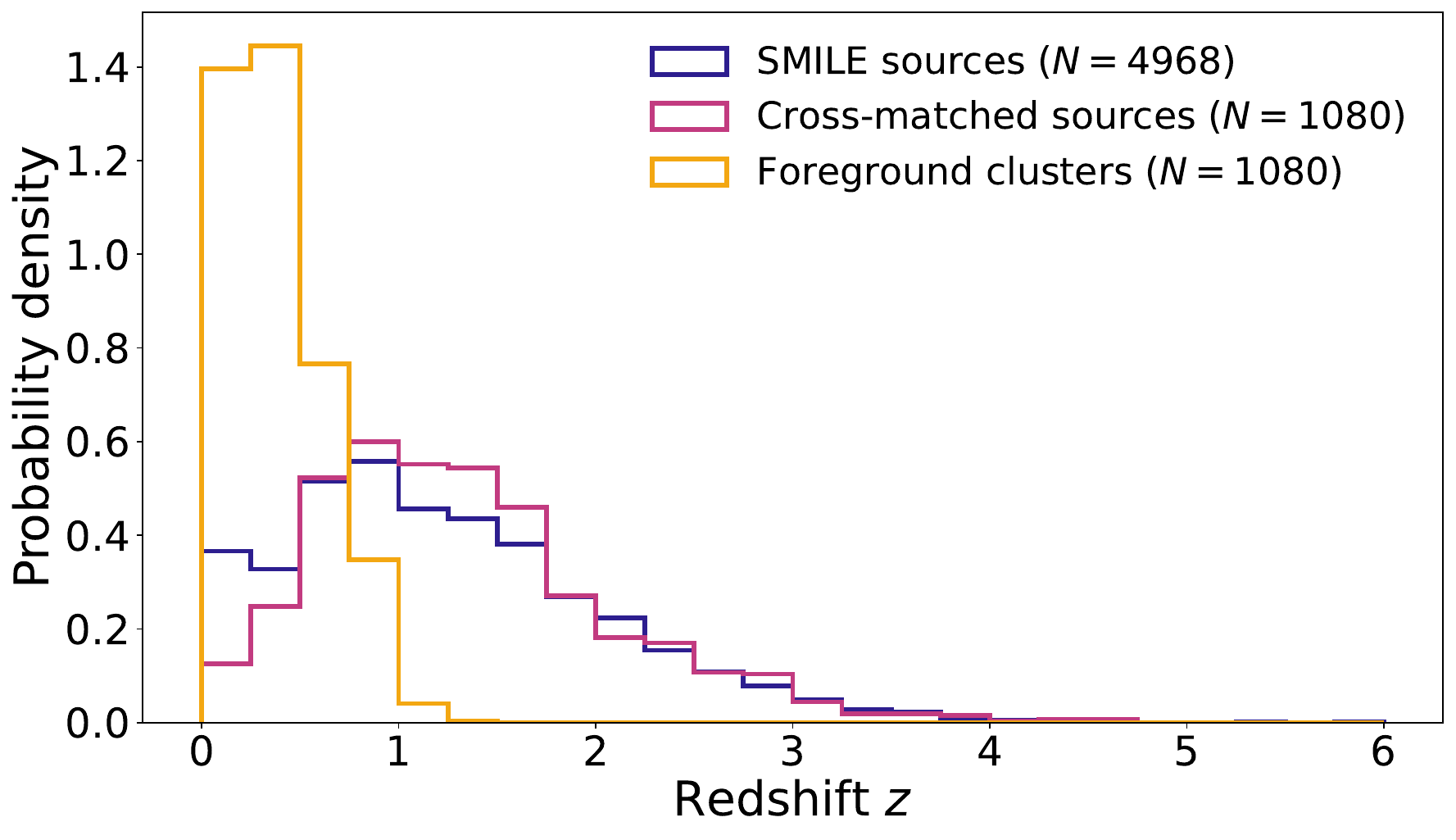}
    \caption{Normalized redshift distributions of the full SMILE
    sample, of the 1080 sources cross-matched to at least one
    foreground cluster, and of their (nearest) matched clusters. The matched sources span a similar redshift range to the parent sample, while the cluster redshifts lie mostly at $z \lesssim 1$, reflecting the depth of the \citet{Wen2024} catalogue.}
    \label{fig:zdist}
\end{figure}

To identify the contribution of foreground galaxy clusters, we
cross-match the SMILE source positions with the cluster catalogue of
\citet{Wen2024}, constructed from the DESI Legacy Imaging Surveys.
The catalogue contains more than 1.5 million galaxy clusters extending
to $z\sim1.5$, with estimated masses and characteristic radii.
For each SMILE source with a measured redshift, we identify all
clusters satisfying
\begin{equation}
    z_{\rm cl}<z_{\rm s}, \qquad
    d\leq R_{200},
\end{equation}
where $d$ is the projected physical separation between the source line
of sight and the cluster centre, computed from the angular separation
according to Eq.~\eqref{eq:projsep}. 
The cross-match identifies 1080 unique SMILE sources lying behind
at least one foreground cluster, involving 1297 unique clusters.
Of these sources, 885 lie behind exactly one cluster and 195
behind two or more, with a maximum of five. For
sources behind multiple clusters, the cluster optical depth is
summed over all intersected clusters
(Eq.~\ref{eq:tau_cluster_sum}). All 1080 matched sources are included
in the cluster analysis. Figure~\ref{fig:zdist} compares the redshift distributions of the
matched sources and their foreground clusters with that of the full
SMILE sample.

\section{Methodology} 
\label{sec:methodology}

We investigate the probability that a distant, compact radio source is
millilensed by a population of low-mass dark matter halos with effective
lens masses $M_l$ in the range $10^{6}$--$10^{9}\,M_\odot$. The
halos are either free-floating (field halos) or bound subhalos of an
intervening galaxy cluster. Field halos provide a baseline probability of millilensing
over the full cosmological distance to the source. For sight lines that also pass through a galaxy cluster, the cluster contributes an additional short segment containing a much denser population of subhalos. The millilensing probability is quantified by the lensing optical depth $\tau$,
the fraction of the sky covered by the effective lensing
cross-sections of the intervening halos. The optical depth thus has two components,
\begin{equation}
    \tau_{\rm total} = \tau_{\rm field} + \tau_{\rm cluster},
    \label{eq:tau_total}
\end{equation}
where $\tau_{\rm field}$ is the contribution of field halos along the
line of sight \citep{Loudas2022} and $\tau_{\rm cluster}$ the additional
contribution of subhalos residing in the intersected foreground cluster. The two terms
are additive because field halos and cluster subhalos can be treated as
disjoint populations at cosmological distances. Figure~\ref{fig:FCF.jpg} illustrates the geometry: a radio-loud quasar is
observed through a line of sight intersecting both field halos and a
foreground galaxy cluster hosting additional substructure.

For the CDM calculations and the Heinze profile test, we account
explicitly for the extended density profile of each halo. For the idealized SIDM core-collapse model, we follow
\citet{Loudas2022} in treating the collapsed central core
as a compact point mass. 
We neglect explicit baryonic components in the lensing calculation,
lens--lens coupling, and the convergence and shear generated by the
smooth host-cluster potential. We further assume spherical halo and
cluster geometries.

Throughout, we adopt a flat $\Lambda$CDM cosmology with the
\citet{Planck2020} parameters: $h = 0.6766$, $\Omega_m = 0.30966$,
$\Omega_\Lambda = 1 - \Omega_m$, $n_s = 0.9665$, and $\sigma_8 = 0.8102$.

\subsection{Millilensing criterion and effective lens mass}
\label{sec:lens_criterion}
A halo can produce multiple images only if its projected central mass density is sufficiently high relative to the lensing geometry. This threshold is set by the critical surface density, $\Sigma_{\rm cr}$. We use this criterion to identify the central region of each halo that can act as an effective millilens.
Following \citet{Loudas2022}, the critical surface density is given by
\begin{equation}
    \Sigma_{\rm cr}(z_{\rm l},z_{\rm s})
    =
    \frac{c^2}{4\pi G}
    \frac{D_{\rm os}}{D_{\rm ol}D_{\rm ls}},
    \label{eq:sigma_crit}
\end{equation}
where $D_{\rm ol}$, $D_{\rm ls}$, and $D_{\rm os}$ are the angular
diameter distances between observer and lens, lens and source, and
observer and source, respectively. In a spatially flat cosmology, the
angular diameter distance between redshifts $z_{\rm A}$ and $z_{\rm B}$
is
\begin{equation}
    D_{\rm A}(z_{\rm A},z_{\rm B})
    =
    \frac{c}{1+z_{\rm B}}
    \int_{z_{\rm A}}^{z_{\rm B}}
    \frac{dz}{H(z)} .
    \label{eq:dang}
\end{equation}

For an extended halo, we define the effective lensing radius
$s_{\rm cr}$ as the projected radius within which the mean enclosed
surface density equals the critical surface density,
\begin{equation}
    \bar{\Sigma}(<s_{\rm cr})
    \equiv \frac{M_{\rm 2D}(<s_{\rm cr})}{\pi s_{\rm cr}^{2}}
    = \Sigma_{\rm cr}.
    \label{eq:critical_radius}
\end{equation}
The corresponding effective lens mass is defined as the projected
cylindrical mass enclosed within this radius,
\begin{equation}
    M_{\rm l} \equiv M_{\rm 2D}(<s_{\rm cr}).
    \label{eq:mlens_def}
\end{equation}

We approximate the lensing cross-section by the area of the
Einstein disk formed by a point mass $M_{\rm l}$
(Eq.~\ref{eq:mlens_def}) placed at the centre of the halo,
\begin{equation}
    \sigma(M_{\rm l},z_{\rm l},z_{\rm s})
    =
    \frac{4\pi G M_{\rm l}}{c^2}
    \frac{D_{\rm ol}D_{\rm ls}}{D_{\rm os}}
    =
    \frac{M_{\rm l}}{\Sigma_{\rm cr}(z_{\rm l},z_{\rm s})}.
    \label{eq:cross_section}
\end{equation}

Halos whose mean enclosed projected surface density never reaches
$\Sigma_{\rm cr}$, or whose projected mass within $s_{\rm cr}$ is
less than $10^6\,M_\odot$, contribute zero optical depth in this
approximation. For this reason, the predicted millilensing
probability is sensitive to the dark matter density profile.
We adopt this cross-section approximation for the fiducial results
presented below. For an extended halo, the range of source positions that produce multiple images depends on the density profile and can differ from
the Einstein ring area. A more careful prediction would additionally
require the survey selection in image separation, flux ratio, and
the exact profile used.

At fixed lens and source redshifts, we determine the parent halo
mass $M$ that produces a specified effective lens mass $M_{\rm l}$
under the adopted density profile. For the NFW and Heinze profiles,
this mapping is obtained numerically. For the SIDM core-collapse
prescription, the effective lens mass is evaluated directly from
the adopted compact-lens relation described in
Sect.~\ref{sec:dm_models}.

We transform the halo mass function into the lens-mass function
using the absolute value of the Jacobian $dM/dM_{\rm l}$,
evaluated at fixed $z$ and $z_{\rm s}$. This factor preserves
the number of objects in corresponding halo-mass and lens-mass
intervals. The physical number density of effective lenses
per unit lens mass is
\begin{equation}
    \frac{dn}{dM_{\rm l}}
    (M_{\rm l},z,z_{\rm s})
    =
    \left.
    \frac{dn}{dM}
    \right|_{M=M(M_{\rm l},z,z_{\rm s})}
    \left|
    \frac{dM}{dM_{\rm l}}
    \right|,
    \label{eq:lens_mf}
\end{equation}
where $dn/dM$ is the mass function of the parent halo or subhalo
population.

\subsection{Dark matter models and density profiles}
\label{sec:dm_models}

Whether a halo contributes to the optical depth, and with what
effective lens mass, depends on its density profile and the
lens--source geometry. We consider three dark matter scenarios,
labelled CDM~A, CDM~B, and SIDM, for both field halos and cluster
subhalos. Under the adopted lensing prescription, these scenarios
form a sequence of increasing lensing efficiency. CDM~A adopts
a relatively shallow concentration--mass relation and produces
the least dense low-mass halos among the scenarios considered.
CDM~B assigns larger concentrations at low mass and consequently
predicts more lenses. The fully core-collapsed SIDM prescription
represents an idealized limiting case in which the central regions
are sufficiently compact to be treated as point lenses.

For the cluster subhalos, we additionally consider the
baryon-influenced, simulation-calibrated profile introduced by
\citet{Heinze2024}. This treatment accounts for the steepening
of the inner density profile found in hydrodynamical simulations
and tests its effect on the cluster optical depth. We apply it
within CDM~B while retaining the same NFW field-halo prescription,
thereby isolating the effect of the internal subhalo profile.

\paragraph{CDM A and CDM B.}
Both CDM models assume an NFW density profile
\citep{Navarro1996},
\begin{equation}
    \rho_{\rm NFW}(r)
    =
    \frac{\delta_{\rm NFW}\rho_{\rm cr}(z)}
    {(r/r_{\rm s})(1+r/r_{\rm s})^2},
    \label{eq:nfw_profile}
\end{equation}
where
\begin{equation}
    \delta_{\rm NFW}
    =
    \frac{200}{3}
    \frac{c_{200}^3}{\mu(c_{200})},
    \qquad
    \mu(c)
    \equiv
    \ln(1+c)-\frac{c}{1+c},
    \label{eq:nfw_delta}
\end{equation}
and
\begin{equation}
    r_{\rm s}
    =
    \frac{r_{200}}{c_{200}}.
\end{equation}
Here, $\rho_{\rm cr}(z)$ is the critical density of the Universe at
redshift $z$ and $c_{200}$ is the halo concentration.

The projected surface-density profile follows
\citet{Wright2000}. The projected mass enclosed within a cylinder of
radius $s=xr_{\rm s}$ is
\begin{equation}
    M_{\rm 2D}(<x)
    =
    \frac{M}{\mu(c_{200})}\,g(x),
    \label{eq:nfw_projected_mass}
\end{equation}
where
\begin{equation}
    g(x)
    =
    \ln\left(\frac{x}{2}\right)+F(x),
\end{equation}
with
\begin{equation}
F(x)
=
\begin{cases}
\dfrac{\operatorname{arccosh}(1/x)}
{\sqrt{1-x^2}},
& x<1, \\[8pt]
1,
& x=1, \\[8pt]
\dfrac{\arccos(1/x)}
{\sqrt{x^2-1}},
& x>1.
\end{cases}
\label{eq:nfw_F}
\end{equation}

The two CDM models differ only in their adopted
concentration--mass relations \citep[see][and references therein]
{Loudas2022},
\begin{equation}
    c_{200}^{\rm A}(M,z)
    =
    6.02
    \left(
    \frac{M}{10^{13}M_\odot}
    \right)^{-0.12}
    \left(
    \frac{1.47}{1+z}
    \right)^{0.16},
    \label{eq:cma}
\end{equation}
and
\begin{equation}
    c_{200}^{\rm B}(M,z)
    =
    10.54
    \left(
    \frac{M}{10^{13}M_\odot}
    \right)^{-0.25}
    \left(
    \frac{1.47}{1+z}
    \right)^{0.16}.
    \label{eq:cmb}
\end{equation}
CDM~A extrapolates a simulation-based concentration--mass relation
to low halo masses, whereas CDM~B adopts a steeper relation that
predicts substantially larger concentrations at
$M\lesssim10^9\,M_\odot$ and, therefore, more efficient millilensing.

\paragraph{SIDM core-collapse model.}
For self-interacting dark matter halos that have undergone
gravothermal core collapse, we adopt an
idealized compact-lens prescription. The collapsed central region is
assumed to be sufficiently compact to act as a point lens, with
an effective lens mass equal to the projected NFW mass enclosed within the
scale radius,
\begin{equation}
    M_{\rm l}
    =
    M_{\rm 2D}(x=1)
    =
    M\,
    \frac{1-\ln 2}{\mu(c_{200})},
    \label{eq:sidM_l_mass}
\end{equation}
where the concentration of the pre-collapse NFW halo follows the CDM~A relation (Eq.~\ref{eq:cma}). The corresponding mapping between $M$ and $M_{\rm l}$, together with its Jacobian, is evaluated from Eq.~\eqref{eq:sidM_l_mass}. This model represents the limiting case in which the entire relevant halo population has undergone gravothermal core collapse.

\paragraph{Heinze cluster-subhalo profile.}
As an alternative extended-profile treatment for cluster subhalos, we
adopt the empirical density profile introduced by
\citet{Heinze2024}. The profile was calibrated on tidally evolved subhalos in the hydrodynamical TNG50 $\Lambda$CDM simulation \citep{Pillepich2019, Nelson2019}. It is given by
\begin{equation}
    \rho_{\rm H}(r)
    =
    \frac{\rho_0}
    {(r/r_{\rm s})^2
    \left[1+(r/r_{\rm s})^\alpha\right]^6},
    \label{eq:heinze_profile}
\end{equation}
with fixed normalization
\begin{equation}
    \rho_0
    =
    10^{4.5}\,
    M_\odot\,{\rm kpc}^{-3},
\end{equation}
and mass-dependent scaling relations
\begin{equation}
    r_{\rm s}
    =
    43.4
    \left(
    \frac{m_{\rm sub}}{10^{10}M_\odot}
    \right)^{0.351}
    {\rm kpc},
    \label{eq:heinze_rs}
\end{equation}
and
\begin{equation}
    \alpha
    =
    2.647
    \left(
    \frac{m_{\rm sub}}{10^{10}M_\odot}
    \right)^{0.0439},
    \label{eq:heinze_alpha}
\end{equation}
 where $m_{\rm sub}$ refers to the mass of the subhalo.

The projected surface density and enclosed projected mass are obtained
by direct numerical integration of Eq.~\eqref{eq:heinze_profile}. Its
approximately isothermal inner behaviour,
$\rho_{\rm H}\propto r^{-2}$, produces a high central projected density
and can satisfy the adopted criticality condition in configurations
where an NFW subhalo remains subcritical.

We apply the Heinze profile only to cluster subhalos because its
scaling relations were calibrated on tidally evolved subhalos
and have not been calibrated for isolated field halos.
We pair this subhalo treatment with the CDM~B field optical depth
computed using NFW halos, adopting this pairing as a benchmark
for assessing the effect of changing the internal subhalo structure.
The comparison with CDM~B using NFW subhalos retains the same
subhalo mass function, cluster geometry, and field term, so it
isolates the effect of the subhalo density profile on the cluster
contribution.

The scaling relations of
Eqs.~\eqref{eq:heinze_rs}--\eqref{eq:heinze_alpha}
are calibrated for $m_{\rm sub}\gtrsim10^{8}\,M_\odot$
and are extrapolated below this mass in our calculation.

\subsection{Optical depth due to field halos}
\label{sec:tau_field}

The millilensing optical depth for a source at redshift $z_s$ due to
field halos is \citep{Zackrisson2007, Loudas2022}
\begin{equation}
    \tau_{\rm field}(z_s) =
    \int_0^{z_s} \left|\frac{c\,dt}{dz}\right| dz
    \int_{M_{l,\rm min}}^{M_{l,\rm max}}
    \sigma(M_l, z, z_s)\,
    \frac{dn}{dM_l}\, dM_l ,
    \label{eq:tau_field}
\end{equation}
with the line-of-sight element
\begin{equation}
    \left|\frac{c\,dt}{dz}\right| = \frac{c}{(1+z)H(z)} ,
    \label{eq:cdtdz}
\end{equation}
and integration limits $M_{l,\rm min} = 10^{6}\,M_\odot$ and
$M_{l,\rm max} = 10^{9}\,M_\odot$, corresponding to the lens-mass range
probed by milliarcsecond-resolution VLBI observations.

For the parent halo abundance in Eq.~(\ref{eq:lens_mf}) we use the
Press--Schechter mass function \citep{Press1974}. We evaluate the mass variance using a real-space
top-hat filter. This prescription, together with
revisions to some source redshifts relative to
\citet{Loudas2022}, is outlined in
Appendix~\ref{appendix:a}.

\subsection{Cluster contribution to the optical depth}
\label{sec:tau_cluster}

For a foreground cluster of mass $M_{\rm cl}$ located at redshift
$z_{\rm cl}$, the lensing optical depth is evaluated in a manner
similar to the field contribution. In this case, however, the
integration along cosmological distance is replaced by the finite
physical extent of the cluster, while the field halo mass function is
replaced by the cluster subhalo mass function (SHMF). We assume that the shape of the subhalo mass function is independent of position within the host cluster, while its
normalization, and hence the local number density of subhalos,
may vary spatially. Under this assumption, the
differential number density of subhalos can be written as
\begin{equation}
\frac{d^2N}{dm_{\rm sub}\,dV}(R,m_{\rm sub})
=
u(R)\,\frac{dN}{dm_{\rm sub}},
\label{eq:separable}
\end{equation}
where $dN/dm_{\rm sub}$ denotes the SHMF integrated over the full
cluster volume, while $u(R)$ describes the radial distribution of
subhalos. We normalize the spatial distribution according to
\begin{equation}
    \int u(R)\,dV = 1.
\end{equation}

For a line of sight with projected separation $d$ from the
cluster centre, the corresponding optical depth is
\begin{equation}
   \tau_{\rm cluster}(z_{\rm cl},z_s,d) = W(d)\int_{M_{l,\rm min}}^{M_{l,\rm max}}\sigma(M_l,z_{\rm cl},z_s)\frac{dN}{dm_{\rm sub}}\left|\frac{dm_{\rm sub}}{dM_l}\right|dM_l .
   \label{eq:tau_cluster}
\end{equation}
Here, $m_{\rm sub}(M_l)$ denotes the subhalo mass associated with a
given lensing mass $M_l$. For the NFW and Heinze profiles, we obtain this mapping from
the critical-density condition in Eq.~\eqref{eq:critical_radius}.
For core-collapsed SIDM, we use the compact-lens mass relation
given in Sect.~\ref{sec:dm_models}.

\begin{figure}
    \centering
    \includegraphics[width=1\linewidth]{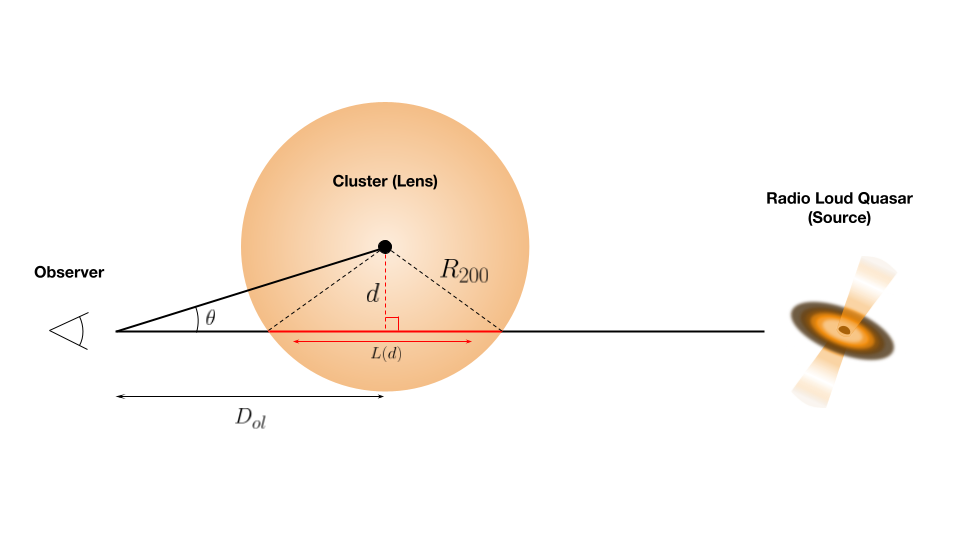}
    \caption{Geometry of a cluster--source system. A compact radio source at redshift $z_s$ is observed at angular separation $\theta$ from the centre of a foreground galaxy cluster at redshift $z_{\rm cl}$, modelled as a sphere of virial radius $R_{200}$. The projected impact parameter $d \approx D_{\rm ol}\,\theta$ (Eq.~\ref{eq:projsep}) sets the physical chord length $L(d)$ (red segment, Eq.~\ref{eq:chord}) traversed by the light ray through the cluster volume, along which the subhalo population contributes to $\tau_{\rm cluster}$. Sight lines with $d > R_{200}$ miss the cluster and have $L(d) = 0$.}
    \label{fig: cluster_geometry}
\end{figure}

The dependence on the position of the line of sight enters through
the quantity
\begin{equation}
W(d)
=
\int_{-L(d)/2}^{+L(d)/2}
u\!\left(\sqrt{d^2+\ell^2}\right)\,d\ell ,
\label{eq:spatial_weight}
\end{equation}
which corresponds to the subhalo spatial distribution integrated
along the path through the cluster. Approximating the host cluster as
a sphere with radius $R_{200}$, a line of sight with $d\leq R_{200}$ traverses a chord of length $L(d)$, as illustrated in Fig.~\ref{fig: cluster_geometry}:
\begin{equation}
L(d)
=
2\sqrt{R_{200}^2-d^2}
=
2R_{200}
\sqrt{1-\left(\frac{d}{R_{200}}\right)^2}.
\label{eq:chord}
\end{equation}
For $d>R_{200}$, the line of sight does not intersect the cluster and
we set $L(d)=0$. The physical projected separation is obtained from
the observed angular separation $\theta$ between the source position
and the cluster centre according to
\begin{equation}
\label{eq:projsep}
d
\simeq
D_{\rm ol}(0,z_{\rm cl})\theta .     
\end{equation}

The abundance of subhalos is described using the evolved SHMF of
\citet{Giocoli2010}, which accounts for tidal stripping and the
subsequent dynamical evolution of subhalos after accretion onto the
host halo. We adopt their parameterization,
\begin{equation}
    \frac{dN}{d\ln m_{\rm sub}}
    =
    N_0^{\rm evol}
    (1+z_{\rm cl})^{1/2}
    \xi^{\alpha'}
    \exp\left(-\beta \xi^3\right),
    \label{eq:shmf}
\end{equation}
where the subhalo-to-host mass ratio is
\begin{equation}
    \xi \equiv \frac{m_{\rm sub}}{M_{\rm cl}}.
\end{equation}
The adopted parameter values are
\begin{equation*}
    N_0^{\rm evol} \simeq 0.03,
    \qquad
    \alpha' \simeq -0.9,
    \qquad
    \beta \simeq 12.27.
\end{equation*}
To assess the influence of the radial distribution of subhalos, we
consider two prescriptions for $u(R)$.

\paragraph{(i) Homogeneous distribution.}
In the simplest case, the subhalo population is assumed to be
uniformly distributed throughout the volume enclosed by $R_{200}$.
The spatial probability density is then
\begin{equation}
u_{\rm hom}(R)
=
\frac{1}{V_{\rm cl}},
\qquad
V_{\rm cl}
=
\frac{4}{3}\pi R_{200}^3 .
\label{eq:u_hom}
\end{equation}
Since $u_{\rm hom}$ is constant along the line of sight,
Eq.~(\ref{eq:spatial_weight}) becomes
\begin{equation}
W_{\rm hom}(d)
=
\frac{L(d)}{V_{\rm cl}} .
\end{equation}
Thus, the optical depth reduces to the usual expression in which the
subhalo number density is multiplied by the physical chord length
through the cluster. We adopt this homogeneous prescription as the
fiducial treatment for all dark matter scenarios.

\paragraph{(ii) Simulation-calibrated distribution.}
Numerical simulations indicate that the radial distribution of
subhalos is not spatially uniform and varies systematically with
cluster-centric distance
\citep{Gao2004,Nagai2004,JimenezMunoz2024}. As an alternative to the
homogeneous approximation, we use the binned subhalo number-density
profile measured in the TNG50 simulation by \citet{Heinze2024}. Over
the radial range within $R_{200}$, this profile is approximately
described by a dependence $n(R)\propto R^{-0.55}$.

We express the corresponding normalized radial distribution as
\begin{equation}
u_{\rm sim}(R)
=
\frac{1}{R_{200}^3}
\nu\!\left(\frac{R}{R_{200}}\right),
\end{equation}
where the dimensionless function $\nu(x)$ satisfies
\begin{equation}
\int_0^1
4\pi x^2 \nu(x)\,dx
=
1 .
\end{equation}
Introducing
$x_d=d/R_{200}$ and
$t=\ell/R_{200}$, the corresponding line-of-sight weight can be
written as
\begin{equation}
W_{\rm sim}(d)
=
\frac{2}{R_{200}^2}
\int_0^{\sqrt{1-x_d^2}}
\nu\,\left(\sqrt{x_d^2+t^2}\right)\,dt .
\label{eq:w_sim}
\end{equation}

Under the separability assumption of Eq.~\eqref{eq:separable},
changing the spatial distribution modifies only the
line-of-sight weight $W(d)$, while the mass-dependent part
of Eq.~\eqref{eq:tau_cluster} remains unchanged. We examine
the impact of this change on the predicted optical depths
in Sect.~\ref{sec:discussion}.

A given source may lie behind more than one cluster in the catalogue.
In such cases, each foreground cluster contributes independently to
the optical depth, and the total cluster contribution is obtained by
summing over all intersected systems,
\begin{equation}
\tau_{\rm cluster}(z_s)
=
\sum_j
\tau_{\rm cluster}
(z_{{\rm cl},j},z_s,d_j).
\label{eq:tau_cluster_sum}
\end{equation}
This linear addition is justified because the subhalo populations
associated with different host clusters are physically distinct.

\subsection{Expected number of millilensing events}
\label{sec:nexp}

For a source with total optical depth
$\tau_{{\rm total},i}$, the probability of at least one
millilensing event is
\begin{equation}
    P_i
    =
    1-\exp\left(-\tau_{{\rm total},i}\right).
    \label{eq:event_probability}
\end{equation}
The expected number of millilensed sources in a sample of
$N_{\rm s}$ objects is therefore
\begin{equation}
    N_{\rm exp}
    =
    \sum_{i=1}^{N_{\rm s}}
    \left[
    1-\exp\left(-\tau_{{\rm total},i}\right)
    \right],
    \label{eq:nexp}
\end{equation}
where
\begin{equation}
    \tau_{{\rm total},i}
    =
    \tau_{{\rm field},i}
    +
    \tau_{{\rm cluster},i}.
    \label{eq:tau_total_source}
\end{equation}
The cluster term is included only for sources whose lines of sight
intersect a foreground cluster. Since
$\tau_{{\rm total},i}\ll1$ for all sources considered here,
Eq.~\eqref{eq:nexp} is accurately approximated by
\begin{equation}
    N_{\rm exp}
    \simeq
    \sum_{i=1}^{N_{\rm s}}
    \tau_{{\rm total},i}.
    \label{eq:nexp_small_tau}
\end{equation}

Assuming that SMILE identifies every millilensed source counted
by Eq.~\eqref{eq:nexp}, we approximate the number of detections
by a Poisson random variable with mean $N_{\rm exp}$,
\begin{equation}
    P(N_{\rm obs}\mid N_{\rm exp})
    =
    \frac{N_{\rm exp}^{N_{\rm obs}}e^{-N_{\rm exp}}}
     {N_{\rm obs}!}.
    \label{eq:poisson}
\end{equation}
Here, $P(N_{\rm obs}\mid N_{\rm exp})$ is the probability of
observing exactly $N_{\rm obs}$ detections for a model with
an expected count of $N_{\rm exp}$.

Since the SMILE analysis of the full sample is ongoing, we do not
assume a particular outcome. Instead, we quantify the compatibility of
each dark matter model with any possible number of detections through
one-sided Poisson p-values, tabulated in
Appendix~\ref{app:pvalues}.

\section{Results}
\label{sec:results}

\subsection{Lensing by field halos}
\label{sec:results_field}

\begin{figure}
    \centering
    \includegraphics[width=\columnwidth]{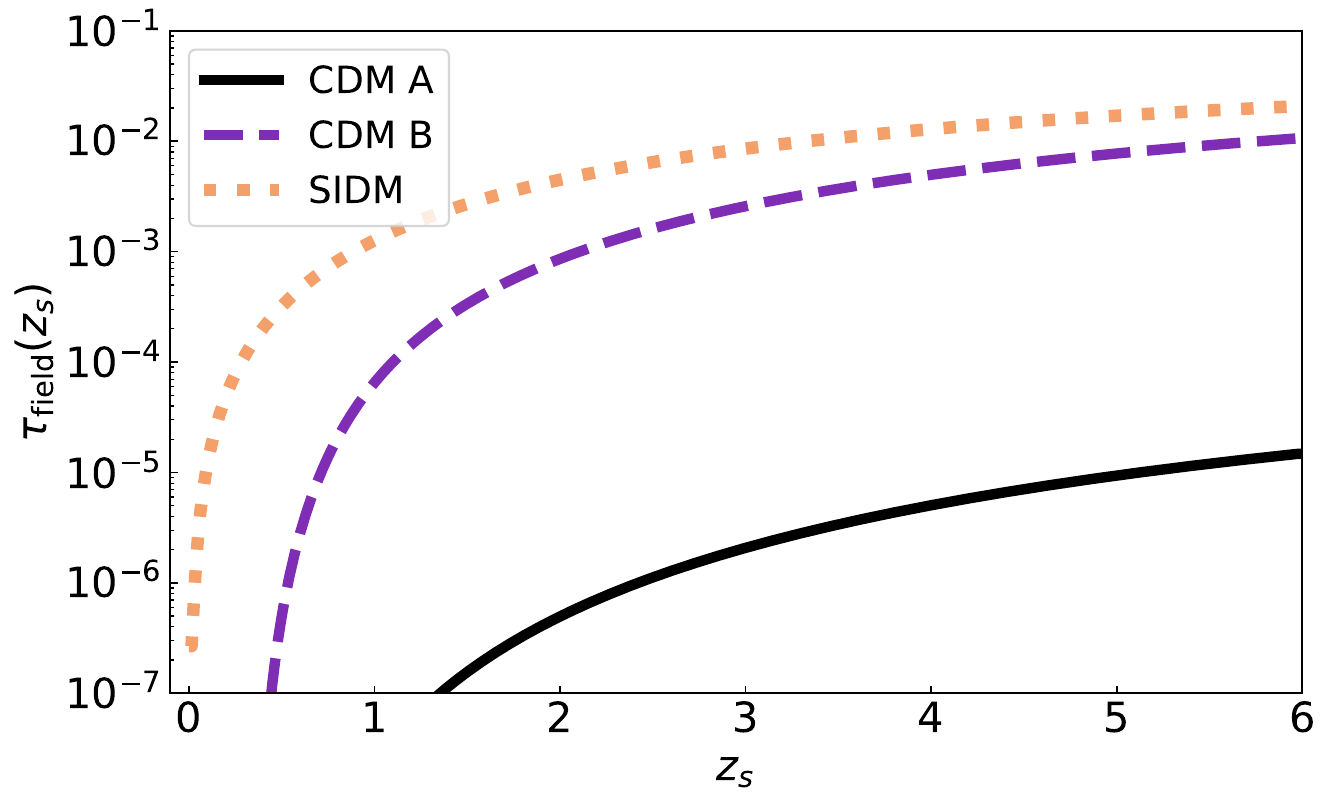}
    \caption{Millilensing optical depth $\tau_{\rm field}$ for a single source as a function of its redshift $z_s$, for the CDM~A, CDM~B, and core-collapsed SIDM models (Sect.~\ref{sec:dm_models}).}
    \label{fig:tau_field}
\end{figure}

Figure~\ref{fig:tau_field} shows the field optical depth $\tau_{\rm field}(z_s)$ for the CDM~A, CDM~B, and SIDM point-lens models. Over the redshift range shown, the optical depth increases with source redshift, with CDM~A predicting the smallest values and the fully core-collapsed SIDM prescription the largest. The difference between the two CDM models reflects their adopted concentration--mass relations: the larger concentrations in CDM~B increase the efficiency of low-mass halos as millilenses. The SIDM prescription yields even larger optical depths because the entire (collapsed) central regions are assumed to be sufficiently compact to act as point lenses. The separation between the curves therefore illustrates the sensitivity of the field prediction to the assumed internal structure of the halos. Across the scenarios we use the same field halo mass function and
the same cluster subhalo mass function. At fixed density profile,
a lower abundance of field halos would reduce the field optical
depth, while a lower abundance of cluster subhalos would reduce
the enhancement along cluster-matched sight lines.

Summing the field-only millilensing probabilities over the full sample of 4968 sources gives approximately $1.5\times10^{-3}$, $2.2$, and $11.8$ expected millilensed sources for CDM~A, CDM~B, and the core-collapsed SIDM point-lens model, respectively. Thus, field halos alone predict substantially less than one event for CDM~A, about two events for CDM~B, and several events for the idealized fully core-collapsed SIDM population. These predictions provide the baseline against which we assess the additional contribution of cluster subhalos.

\subsection{Cluster contribution for each dark matter model}
\label{sec:results_cluster}

We next quantify the millilensing probability induced by cluster
subhalos along the 1080 matched sight lines
(Sect.~\ref{sec:crossmatch}), with the cluster term summed over all
intersected clusters (Eq.~\ref{eq:tau_cluster_sum}). All scenarios
share the same cluster geometry and subhalo mass function and they
differ only in the subhalo density profile and concentration
(Sect.~\ref{sec:dm_models}). For each model we present the
distribution of the cluster-to-field optical depth ratio in bins of
source redshift. For each model, we calculate the cluster-to-field optical-depth ratio at each matched source redshift for which both optical depths are
positive. For clarity, the histograms show only ratios $\tau_{\rm cluster}/\tau_{\rm field}\geq 10^{-4}$. The medians include all positive ratios in the corresponding sample, and the display cut does not enter the expected counts. The uncertainties quoted for the medians are 68\% bootstrap confidence intervals obtained by resampling the sight lines. They reflect sampling variability within the adopted model and catalogue, rather than uncertainties in the physical modelling.

\begin{figure}[!ht]
    \centering
    \includegraphics[width=\columnwidth]{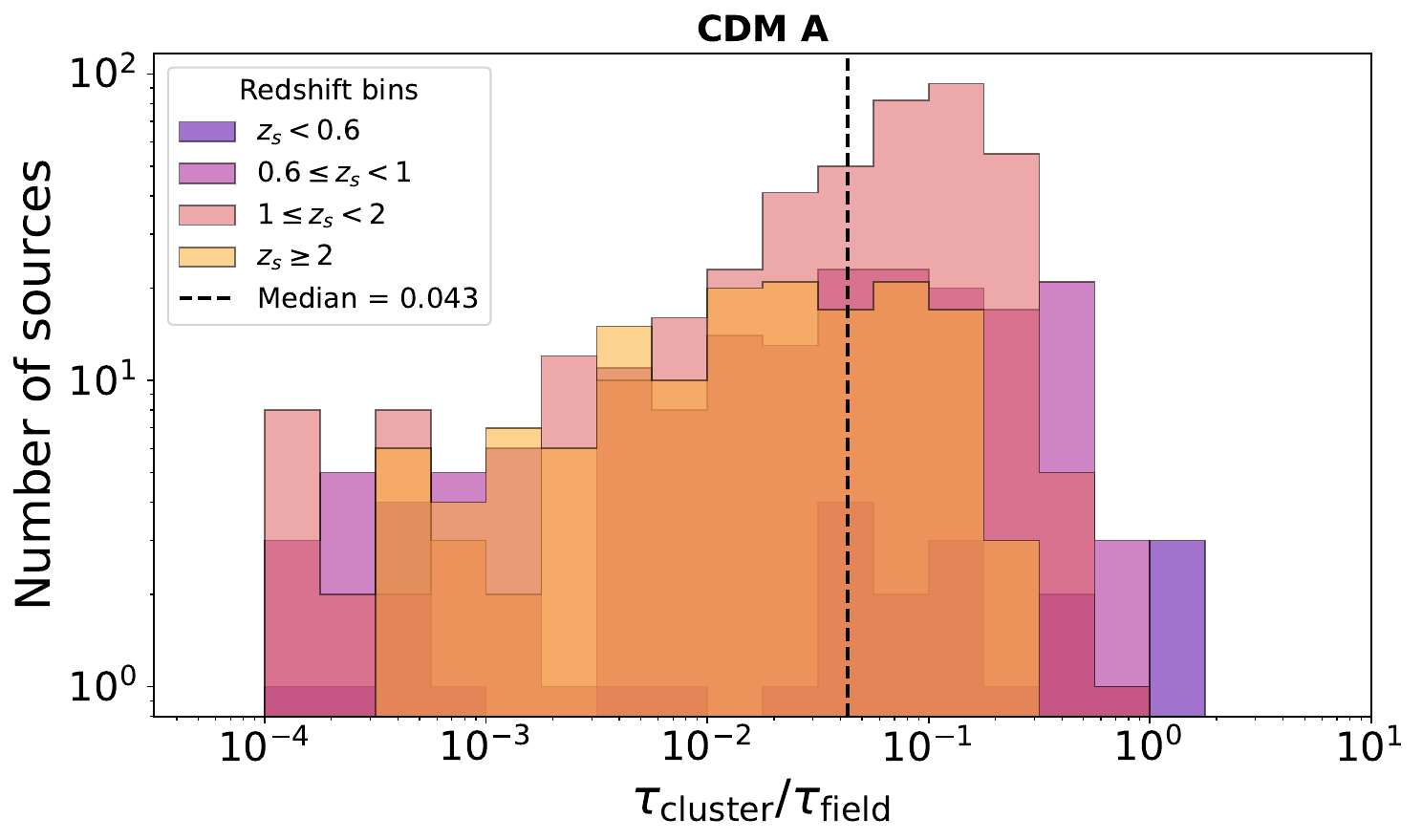}
    \caption{Cluster-to-field optical-depth ratio for CDM~A, grouped by source redshift. Both optical depths are positive along 831 of the 1080 matched sight lines. The histogram shows the 759 sight lines with $\tau_{\rm cluster}/\tau_{\rm field}\geq10^{-4}$. The dashed line marks the median over all 831 positive ratios.}
    \label{fig:ratio_CDM_A}
\end{figure}

\paragraph{CDM A.}
For CDM~A, the computed cluster optical depth is zero along 249 of
the 1080 matched sight lines (23\%), because no subhalo within the
adopted mass limits produces a lens in the sampled effective
lens-mass range for those lens--source geometries. Among the remaining 831 sight lines, the median cluster optical
depth is $\tau_{\rm cluster}=(4.16^{+0.35}_{-0.47})\times10^{-9}$,
and the median cluster-to-field optical-depth ratio is $\tau_{\rm cluster}/\tau_{\rm field} = (4.29^{+0.47}_{-0.25})\times10^{-2}$ (Fig.~\ref{fig:ratio_CDM_A}).
The ratio exceeds unity along three sight lines, at $z_s=0.452$, $0.460$, and $0.559$, where the cluster optical depths are $3.7\times10^{-13}$, $8.8\times10^{-13}$, and $5.7\times10^{-11}$, respectively. Thus, although the cluster contribution is comparable to or larger than the field contribution along these three sight lines, the total optical depth remains very small ($\tau_{\rm field}+\tau_{\rm cluster} \lesssim 1.2\times10^{-10}$).

\paragraph{CDM B: NFW versus baryon-influenced subhalos.}
For CDM~B we consider two treatments of the same underlying model:
the dark-matter-only NFW profile and the Heinze profile, which
represents subhalos whose inner structure has been steepened by
baryonic effects in TNG50 (Sect.~\ref{sec:dm_models}). Both use the
CDM~B field term as denominator, so their difference isolates the
subhalo density profile.

\begin{figure}[!ht]
    \centering
    \includegraphics[width=\columnwidth]{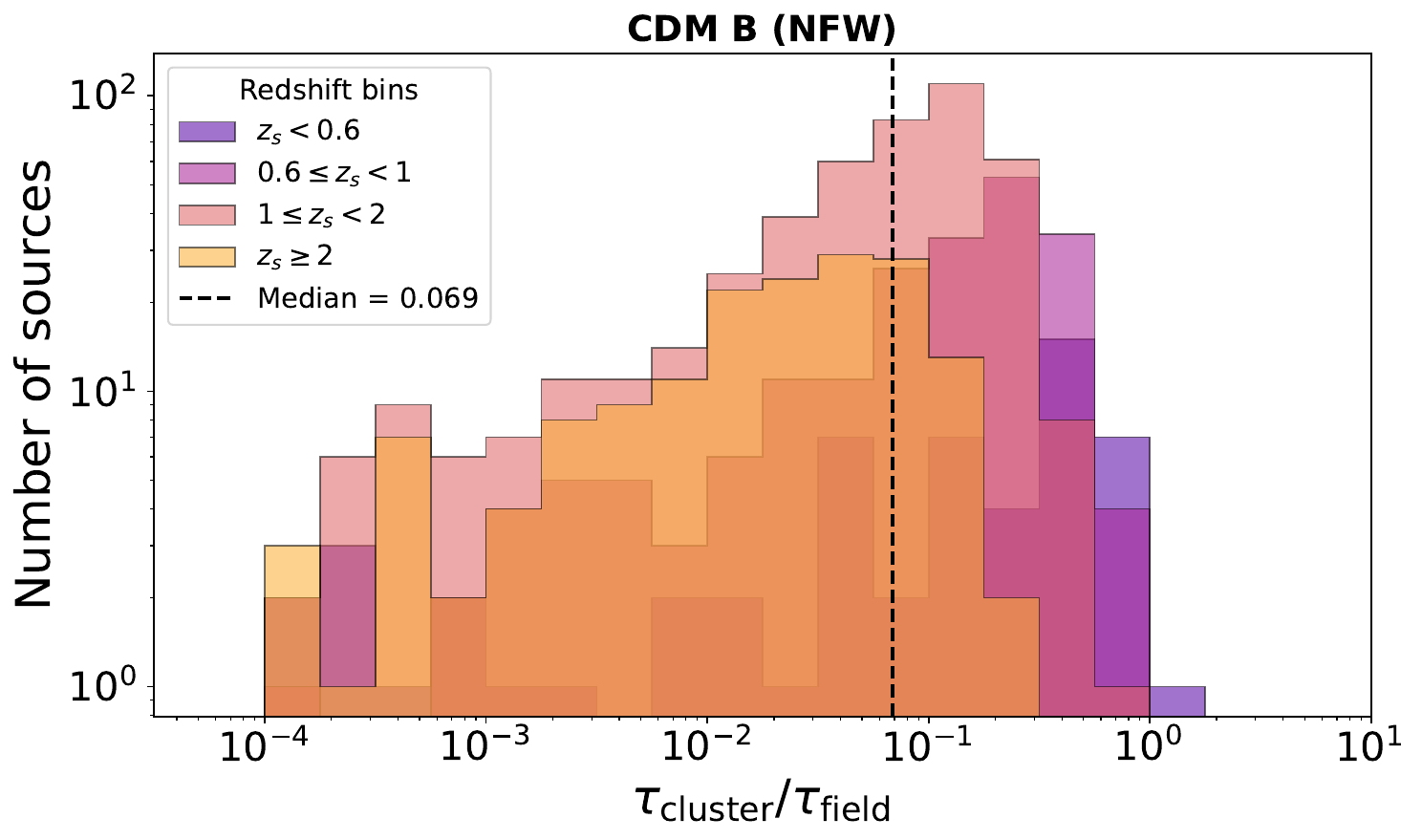}
    \caption{Cluster-to-field optical-depth ratio for CDM~B with NFW subhalos, grouped by source redshift. Both optical depths are positive along 926 of the 1080 matched sight lines. The histogram shows the 872 sight lines with $\tau_{\rm cluster}/\tau_{\rm field}\geq10^{-4}$. The dashed line marks the median over all 926 positive ratios.}
    \label{fig:ratio_CDM_B}
\end{figure}

With NFW subhalos (Fig.~\ref{fig:ratio_CDM_B}), 926 of the 1080
matched sight lines have positive cluster optical depth. Among these
sight lines, the median cluster optical depth is
$\tau_{\rm cluster}=(1.04^{+0.09}_{-0.06})\times10^{-5}$, and the
median cluster-to-field ratio is
$\tau_{\rm cluster}/\tau_{\rm field}
=(6.86^{+0.58}_{-0.76})\times10^{-2}$. The ratio exceeds unity
along one sight line, at $z_s=0.452$, where it reaches 1.2.

With Heinze subhalos (Fig.~8), the median cluster optical depth over
all 1080 matched sight lines is $\tau_{\rm cluster}=(1.04^{+0.04}_{-0.05})\times10^{-5}$. Among the 1038 sight lines with positive CDM~B field optical depth, the median cluster-to-field ratio is
$\tau_{\rm cluster}/\tau_{\rm field} =(7.00^{+0.41}_{-0.54})\times10^{-2}$.

Replacing NFW with the Heinze profile changes the picture in two
ways. First, every sight line acquires a nonzero cluster optical
depth. The steeper, approximately isothermal inner profile supports
a supercritical central region, yielding a cluster contribution
along all 154 sight lines for which the NFW treatment predicts none.
Figure~\ref{fig:heinze_nfw} shows the profile dependence at the
level of individual cluster--source pairs: where the NFW optical
depth is small, the Heinze values remain around
$\tau_{\rm Heinze}\sim{\rm few}\times10^{-6}$, while in the regime
of efficient NFW lensing, the two treatments converge, with the
Heinze values generally falling below the NFW values.

The colour coding also shows that, at comparable $\tau_{\rm NFW}$,
sight lines with smaller $d/R_{200}$ generally have larger
$\tau_{\rm Heinze}$. The path length through the cluster, longer
for smaller impact parameters, enters both treatments identically
and cancels in their ratio; the trend instead reflects the
different origin of the scatter in the two optical depths.
Among pairs with positive optical depth in both treatments, the
16th-to-84th percentile widths are $2.4$ dex for NFW, $0.70$ dex
for Heinze, and $0.40$ dex for the path length. At fixed host radius, a smaller $d/R_{200}$ corresponds to a
longer chord through the cluster. Across the clusters in
Fig.~\ref{fig:heinze_nfw}, the physical chord length also depends
on $R_{200}$. The effect of the profile change is greatest along sight lines with a weak or absent NFW cluster
contribution.

\begin{figure}[!ht]
    \centering
    \includegraphics[width=\columnwidth]{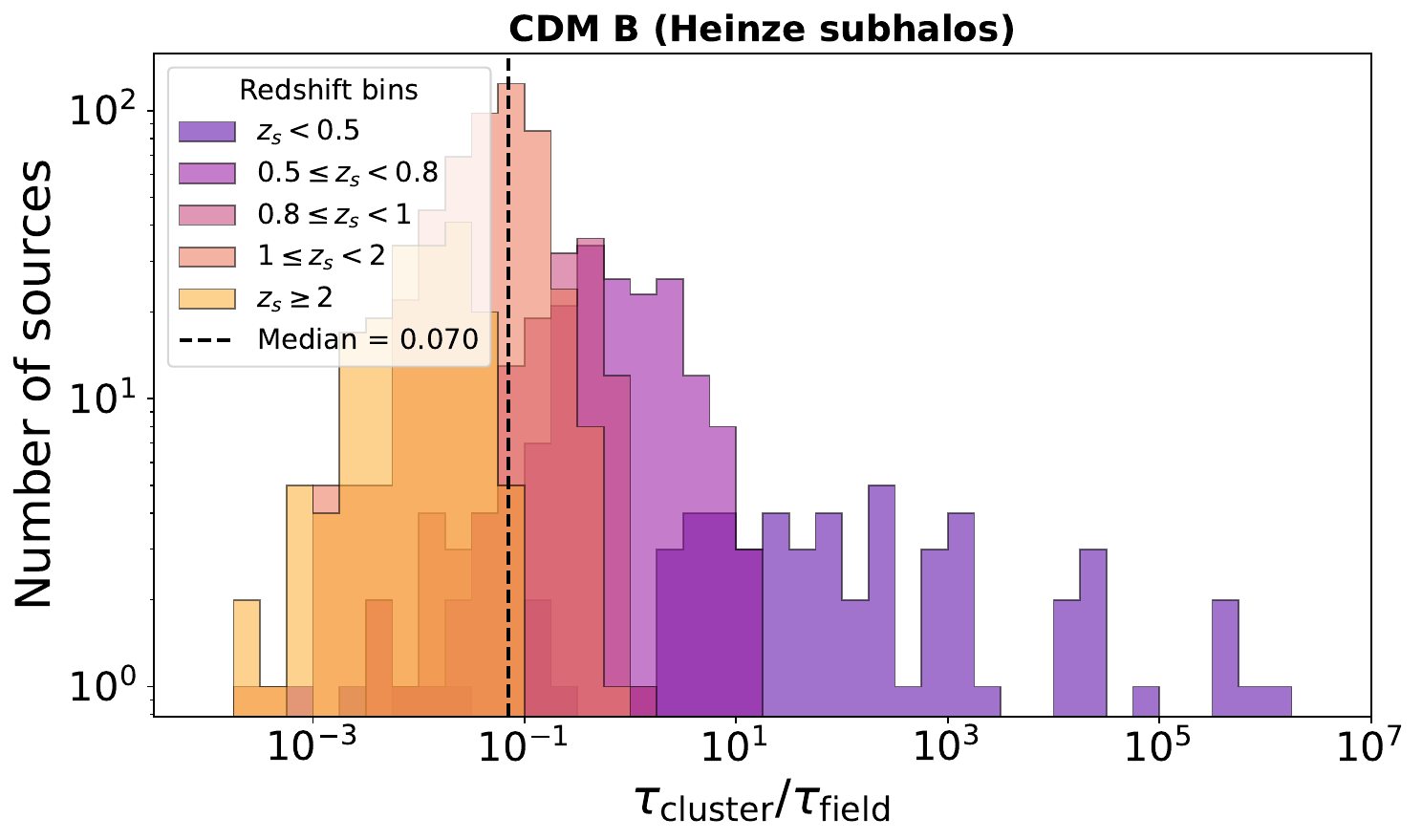}
    \caption{Cluster-to-field optical-depth ratio for CDM~B with Heinze subhalos, grouped by source redshift. All 1080 matched sight lines have positive cluster optical depth. The ratio is defined for the 1038 sight lines with positive CDM~B field optical depth, of which 1037 have $\tau_{\rm cluster}/\tau_{\rm field}\geq10^{-4}$ and are shown. The dashed line marks the median over all 1038 finite ratios.}
    \label{fig:ratio_Heinze}
\end{figure}

Second, the Heinze cluster contribution exceeds the CDM~B field
contribution along 125 of the 1038 sight lines with a finite
cluster-to-field ratio (Fig.~\ref{fig:ratio_Heinze}). Of these, 124
have $z_s<0.8$. The four most extreme ratios all exceed $10^5$ and
occur at $0.30<z_s<0.32$, where the field optical depth is particularly
small. For example, at $z_s=0.301$, the cluster and field optical
depths are $8.4\times10^{-7}$ and $7.3\times10^{-13}$, respectively.
The ratio therefore reaches $1.1\times10^6$, even though the total
millilensing optical depth is only $8.4\times10^{-7}$. A further
42 sight lines have positive Heinze cluster optical depth and zero
computed CDM~B field optical depth. Their ratios are undefined, but
they are included in the survey forecast and together contribute
approximately $2.2\times10^{-5}$ expected events.

\begin{figure}[!ht]
    \centering
    \includegraphics[width=\columnwidth]{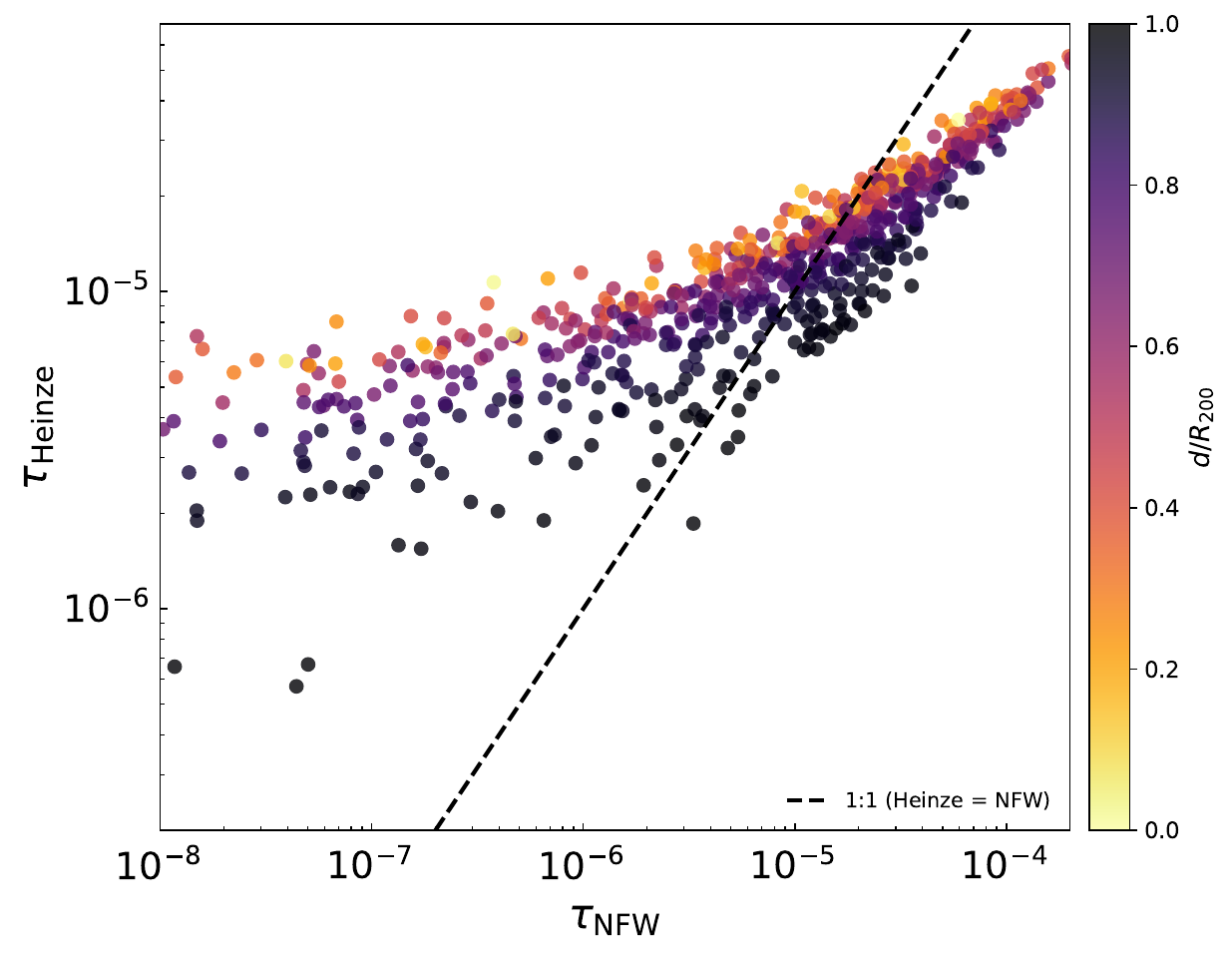}
    \caption{Pair-by-pair comparison of the cluster optical depth
    computed with the Heinze profile against the CDM~B NFW value for
    the 885 single-cluster pairs, colour-coded by the normalized impact
    parameter $d/R_{200}$. The dashed line marks equality. The pairs
    with $\tau_{\rm NFW} = 0$ but $\tau_{\rm Heinze} > 0$ lie outside
    the plotted range.}
    \label{fig:heinze_nfw}
\end{figure}

\begin{figure}
    \centering
    \includegraphics[width=\columnwidth]{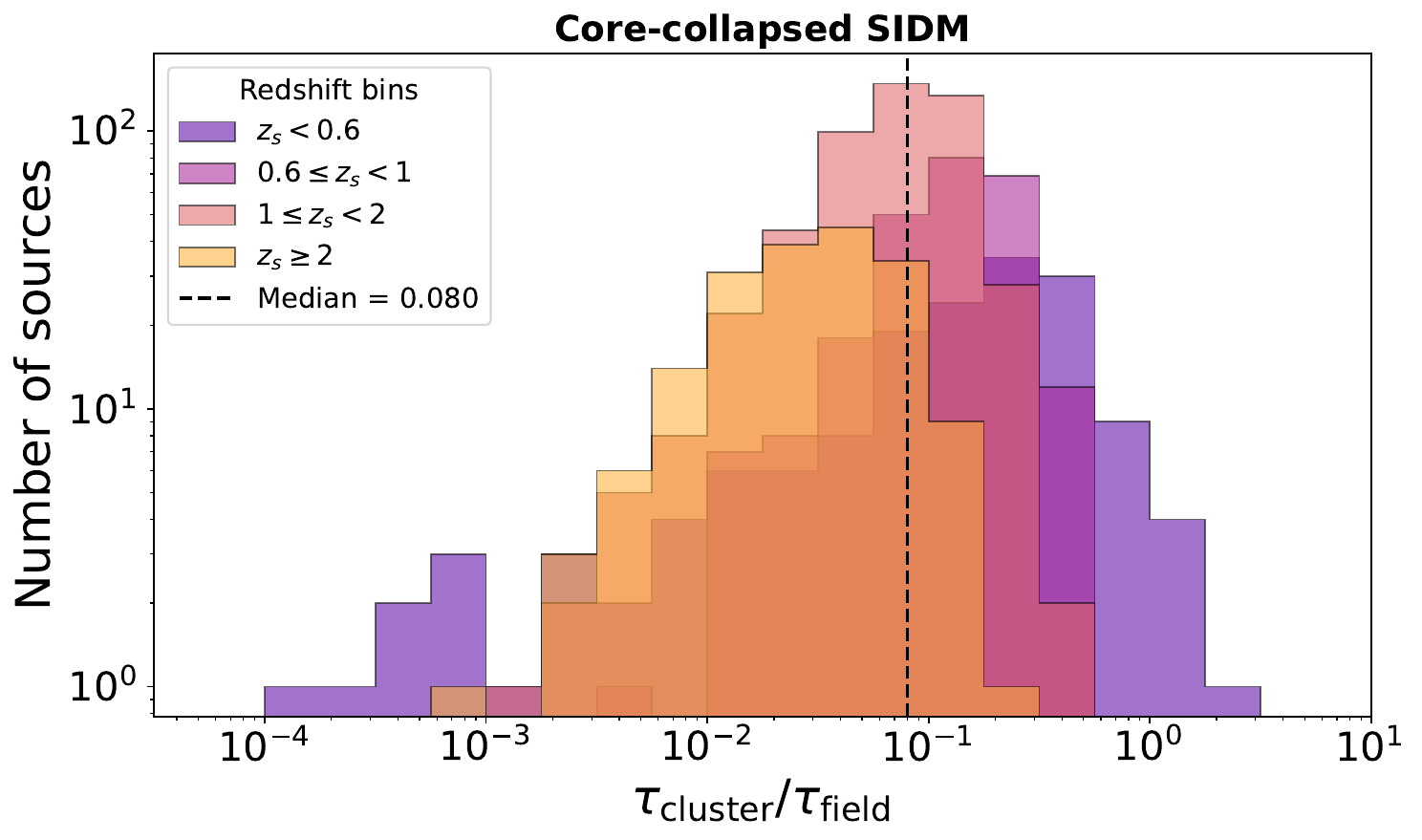}
    \caption{Cluster-to-field optical-depth ratio for core-collapsed SIDM, grouped by source redshift. All 1080 matched sight lines have ratios above the display threshold of $10^{-4}$. The dashed line marks the median over the full matched sample.}
    \label{fig:ratio_SIDM}
\end{figure}

\paragraph{Core-collapsed SIDM.}
The idealized fully core-collapsed SIDM model gives the largest
median cluster optical depth of the four treatments,
$\tau_{\rm cluster}=(1.342^{+0.028}_{-0.048})\times10^{-4}$.
Both the field and cluster optical depths are positive along all 1080 matched sight lines. The median cluster-to-field ratio over this full sample is $\tau_{\rm cluster}/\tau_{\rm field}=(8.01^{+0.30}_{-0.32})\times10^{-2}$ (Fig.~\ref{fig:ratio_SIDM}). The ratio exceeds unity along five sight lines, all at $z_s<0.3$. One of these sight lines intersects two foreground clusters, both of which contribute to its cluster optical depth.

\subsection{Cross-model comparison}
\label{sec:results_ratios}

\begin{figure}[!ht]
    \centering
    \includegraphics[width=\columnwidth]{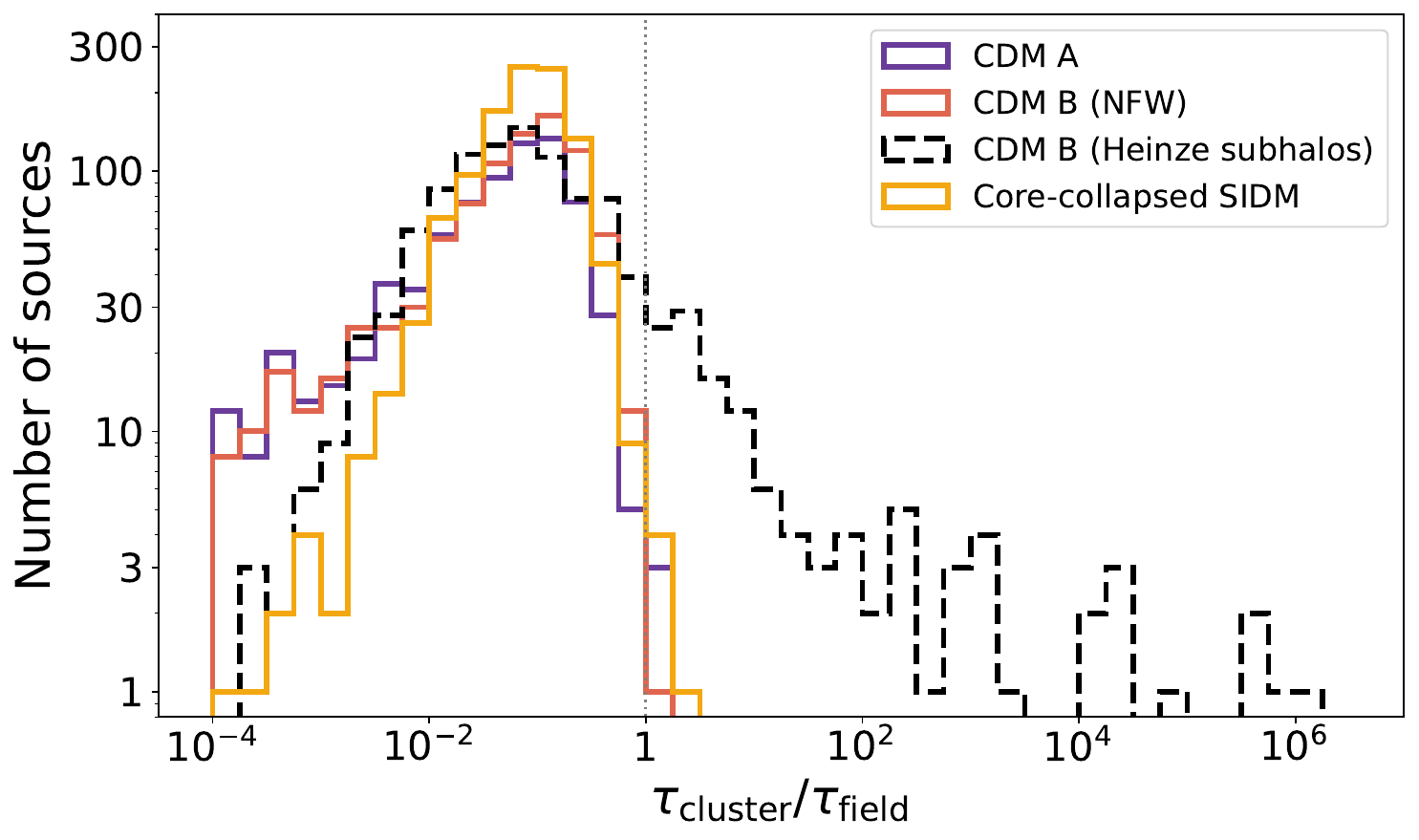}
    \caption{Distributions of the cluster-to-field optical-depth ratio across the full redshift range of the cluster-matched sample. Each histogram includes sight lines with positive field and cluster optical depths and shows ratios of $10^{-4}$ or greater. Both CDM~B treatments use the same NFW field prediction. The dotted line marks $\tau_{\rm cluster}=\tau_{\rm field}$.}
    \label{fig:ratio_models}
\end{figure}

Figure~\ref{fig:ratio_models} compares the four treatments across the
full source-redshift range of the cluster-matched sample. For each
treatment, we evaluate the median over all sight lines with positive
field and cluster optical depths, including ratios below the display
threshold of $10^{-4}$. The median cluster-to-field optical-depth
ratios are $0.0429^{+0.0047}_{-0.0025}$ for CDM~A,
$0.0686^{+0.0058}_{-0.0076}$ for CDM~B with NFW subhalos,
$0.0700^{+0.0041}_{-0.0054}$ for CDM~B with Heinze subhalos, and $0.0801^{+0.0030}_{-0.0032}$ for core-collapsed SIDM.

Across the four treatments, the median cluster contribution is
therefore $4.3$--$8.0\%$ of the field contribution. Within CDM~B,
the ratio of the Heinze and NFW medians is
$1.02^{+0.10}_{-0.07}$. The distinction between the two profiles
is most apparent above unity: among sight lines with a finite,
positive ratio, the cluster optical depth exceeds the field optical
depth along 125 of 1038 sight lines for Heinze subhalos and one of
926 for NFW subhalos.

\subsection{Cluster enhancement and expected millilensing counts}

To quantify the effect of intervening clusters, we first compare
the expected numbers of millilensed sources with and without the
cluster contribution for the same 1080 cluster-matched sources.
Table~\ref{tab:nexp} lists the field-only and combined predictions,
calculated using Eq.~\eqref{eq:nexp}, with the cluster term summed
over all foreground clusters intersected by each sight line.
Clusters increase the expected counts within this matched sample
by $3.5\%$ for CDM~A, $4.6\%$ for CDM~B with NFW subhalos,
$3.0\%$ for CDM~B with Heinze subhalos, and $6.6\%$ for the
core-collapsed SIDM model. Within CDM~B, the NFW and Heinze
subhalos add approximately $0.024$ and $0.016$ expected
events, respectively. These increases are calculated from the
summed lensing probabilities of the 1080 matched sources.
Across the full source-redshift range, the median cluster-to-field
optical-depth ratio among sight lines with positive field and cluster
optical depths ranges from $4.3\%$ to $8.0\%$ across the four treatments.

\begin{table*}[!ht]
\caption{Expected number of millilensed sources among the 1080
cluster-matched SMILE sources. The field-only prediction,
$N_{\rm exp,field}$, and the combined field-plus-cluster prediction,
$N_{\rm exp}$, are calculated for the same sources using
Eq.~\eqref{eq:nexp}. The cluster term includes all foreground clusters
intersected by each sight line. The final column gives the fractional
increase, $100\,(N_{\rm exp}-N_{\rm exp,field})/N_{\rm exp,field}$,
evaluated before rounding the expected counts. The two CDM~B treatments
share the same field prediction and differ in the cluster-subhalo
density profile.}
\label{tab:nexp}
\centering
\begin{tabular*}{\textwidth}{@{\extracolsep{\fill}}lccc@{}}
\hline\hline
Dark matter model & $N_{\rm exp,field}$ & $N_{\rm exp}$
& Cluster increase (\%) \\
\hline
CDM A
& $3.54\times10^{-4}$ & $3.67\times10^{-4}$ & $3.5$ \\
CDM B (NFW)
& $0.517$ & $0.541$ & $4.6$ \\
CDM B (Heinze)
& $0.517$& $0.533$ & $3.0$ \\
SIDM (core-collapsed) 
& $2.77$ & $2.95$ & $6.6$ \\
\hline
\end{tabular*}
\end{table*}

\begin{figure}[!ht]
    \centering
    \includegraphics[width=\columnwidth]{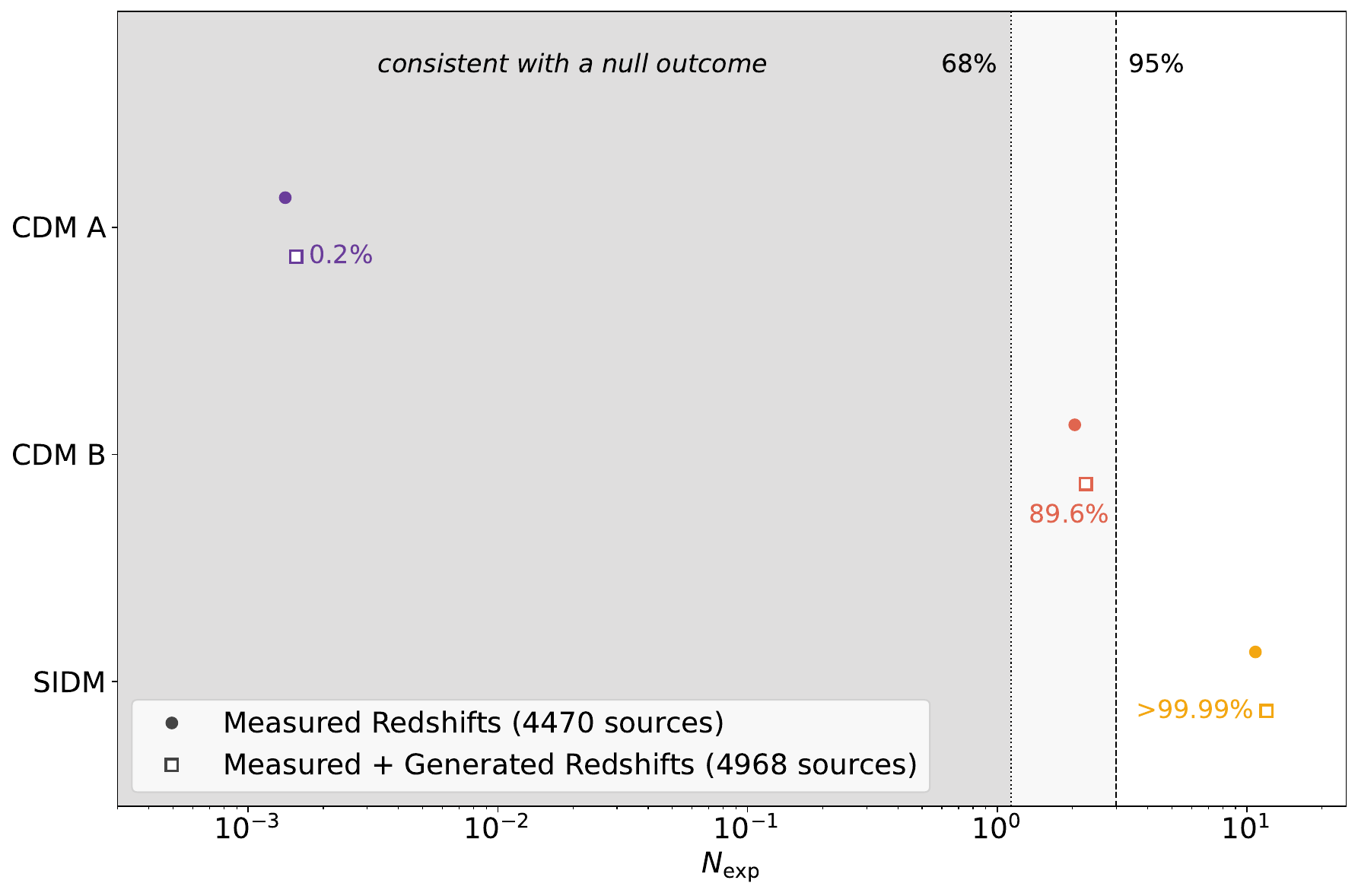}
    \caption{Expected number of millilensing events $N_{\rm exp}$ for
    each dark matter model, including both field and cluster
    contributions. Filled circles represent the 4470 sources with
    measured redshifts; open squares represent the full sample of
    4968 sources, including those with generated redshifts.
    The shaded regions extend to the 68\% and 95\% one-sided Poisson
    upper limits on $N_{\rm exp}$ for a hypothetical null result,
    marked by the vertical lines. The percentages beside the
    full-sample points give $100(1-p_0)$, where
    $p_0=e^{-N_{\rm exp}}$ is the one-sided Poisson p-value
    for zero detections.}
    \label{fig:forest}
\end{figure}

Including the cluster term for the 1080 matched sources, the
expected counts for the full SMILE sample are
$N_{\rm exp}\simeq1.6\times10^{-3}$, $2.3$, and $12$
for CDM~A, CDM~B with NFW subhalos, and the core-collapsed
SIDM model, respectively (Fig.~\ref{fig:forest} and
Table~\ref{tab:B1}). These counts use the fiducial effective
point-lens approximation for the cross-section.

\section{Discussion and conclusions}
\label{sec:discussion}

Building on \citet{Loudas2022}, we have reassessed the millilensing
optical depth for the SMILE sample with two extensions. First, we
include an explicit cluster contribution, calculated along the
chord through each cluster within $R_{200}$ and summed over all
clusters intersected by a given sight line. Second, we test the
sensitivity of this contribution to the assumed subhalo density
profile. For this test, we replace the dark-matter-only NFW profile
with the baryon-influenced, simulation-calibrated profile of
\citet{Heinze2024}.

For the full SMILE sample, the expected number of millilensed sources ranges from $N_{\rm exp}\simeq1.6\times10^{-3}$ for CDM~A to $\simeq12$ for the idealized fully core-collapsed SIDM prescription. A null outcome would be consistent with both CDM models and would disfavor the core-collapsed SIDM scenario ($p_0\simeq6.2\times10^{-6}$). A single detection would already be in strong tension with CDM~A. Under CDM~B with NFW subhalos, the probability of ten or more
detections is $P(N_{\rm obs}\geq10)\simeq1.3\times10^{-4}$.

The cluster contribution is expected to remain subdominant because the enhancement in the local matter density is confined to a short path through the cluster. By definition, the mean enclosed density within $R_{200}$ is $200\,\rho_{\rm cr}(z)$, but this overdense region extends over a path of at most $2R_{200}$, which is small compared with the cosmological line of sight contributing to the field optical depth. For the 1080 cluster-matched sources, clusters increase the summed expected number of millilensed sources by approximately $3.0$--$6.6\%$ across the scenarios considered here (Table~\ref{tab:nexp}). Among sight lines with positive field and cluster optical depths, the median cluster-to-field optical-depth ratio ranges from $4.3\%$ to $8.0\%$ across the four treatments. These medians describe the individual sight-line ratios, whereas the increase in expected counts is calculated from the summed lensing probabilities for the entire matched sample. The large differences in absolute expected counts between dark matter models are driven primarily by the sensitivity of the field-halo contribution to the adopted density profile.

We also tested the sensitivity of these results to the spatial distribution of subhalos by replacing the homogeneous prescription with the normalized nonuniform distribution described in Sect.~\ref{sec:tau_cluster}, while keeping the subhalo mass function and internal density profiles fixed. Across the four treatments, this reduces the summed cluster optical depth by approximately $0.5$--$1.2\%$. Its effect on the total expected number of millilenses is smaller still, because the field contribution dominates. The radial weighting can produce larger changes along individual sight lines, and the cluster contribution remains subdominant in the survey-wide prediction under both spatial prescriptions.

At low source redshift, the computed CDM field optical depth is small. In the Heinze treatment, cluster subhalos can therefore dominate the millilensing probability along individual sight lines, even when the total optical depth is small.

Within CDM~B, the NFW and Heinze treatments yield similar median
cluster-to-field ratios of $6.9\%$ and $7.0\%$, respectively. The choice of profile has a larger effect on the high-ratio tail. The Heinze profile produces lensing along the 154 matched sight lines for which the NFW cluster optical depth is zero and gives more sight lines with a cluster contribution larger than the field contribution. Across the scenarios
considered, the fully core-collapsed SIDM model yields the largest median cluster optical depth. These results illustrate the sensitivity of the cluster contribution to the assumed
internal structure of the subhalos.

Our cluster modelling rests on several simplifying assumptions. We assume a spherical cluster traversed along a geometric chord and adopt the evolved SHMF of \citet{Giocoli2010}. We neglect triaxiality, explicit baryonic components in the lensing calculation, lens--lens coupling, and shear from the host cluster potential, and do not explicitly model tidal disruption near the cluster centre. The Heinze scaling relations are extrapolated below their calibration range for the lowest subhalo masses. The redshift coverage of the cluster catalogue also limits our estimate. For sources beyond $z_s\simeq1.5$, the calculation includes foreground clusters only up to $z_{\rm cl}\simeq1.5$. The cluster-to-field optical-depth ratio generally
decreases with source redshift in our calculation.

Intervening galaxy clusters increase the expected millilensing
counts among the 1080 matched sources by approximately
$3.0$--$6.6\%$. The absolute expected counts are dominated by
the field contribution and its sensitivity to the adopted dark
matter profile. The choice of subhalo density profile influences
which sight lines have the largest cluster-to-field ratios.
Low-redshift sources behind clusters are therefore particularly
diagnostic configurations for cluster-assisted millilensing,
even though the expected number of such events is small.

\begin{acknowledgements}
This research is funded by the European Union. Views and opinions expressed are, however, those of the authors only and do not necessarily reflect those of the European Union or the European Research Council Executive Agency. Neither the European Union nor the granting authority can be held responsible for them. V.P. is supported by ERC grant mw-atlas project no. 101166905. C.S., C.C. and D.B. acknowledge support from the European Research Council (ERC) under the Horizon ERC Grants 2021 programme under grant agreement No. 101040021. N.L. acknowledges support from the Venture Forward Fellowship of the Department of Astrophysical Sciences at Princeton University. 
\end{acknowledgements}

\bibliographystyle{aa}
\bibliography{sample}

\begin{appendix}
\onecolumn
\section{Mass variance}
\label{appendix:a}

We follow the Press--Schechter formalism and notation
of \citet{Loudas2022}, but adopt a real-space top-hat
filter in place of the sharp-$k$ filter when evaluating
the mass variance. Below, we describe the smoothing
prescription and normalization used in our calculation.

\paragraph{Halo mass function.}

Following \citet{Loudas2022}, the differential halo
mass function is
\begin{equation}
n(M,z)\equiv\frac{dN}{dM}
=
\sqrt{\frac{2}{\pi}}\,
\frac{\rho_m(z)}{M}\,
\frac{\delta_c(z)}{\sigma_M^2}\,
\left|\frac{d\sigma_M}{dM}\right|
\exp\!\left[-\frac{\delta_c^2(z)}{2\sigma_M^2}\right],
\label{eq:PS_hmf_appendix}
\end{equation}
where $\rho_m(z)=\rho_m(0)(1+z)^3$ is the mean physical matter
density at redshift $z$, $\delta_c(z)$ is the overdensity of
a structure collapsing at redshift $z$ linearly
extrapolated to the present epoch, and $\sigma_M$
is the present-day rms linear density fluctuation
on mass scale $M$.
The collapse threshold is written as
\begin{equation}
\delta_c(z)=\frac{\delta_c(0)}{D(z)},
\label{eq:delta_c_appendix}
\end{equation}
where $D(z)$ is the linear growth factor normalized
to $D(0)=1$.
For a detailed discussion of the formalism, see
\citet{Mo2010} and Appendix~A of \citet{Loudas2022}.

\paragraph{Top-hat smoothing and normalization.}

We adopt a real-space top-hat filter, following the
standard cosmological convention for defining
$\sigma_8$.
Specifically, $\sigma_8$ is the rms linear matter
density contrast at $z=0$, smoothed with a spherical
real-space top-hat of comoving radius
$R_8=8\,h^{-1}\,{\rm Mpc}$.
Our prescription therefore uses the same smoothing
window to evaluate the mass variance and to normalize
the power spectrum through $\sigma_8$.

The Fourier-space representation of this window is
\begin{equation}
W(x)=3\,\frac{\sin x-x\cos x}{x^3},
\qquad x=kR,
\label{eq:tophat_window}
\end{equation}
with $W(0)=1$.
Following the notation of \citet{Loudas2022}, the
smoothing radius and mass are related by
\begin{equation}
R(M)=
\left(\frac{M}{\gamma_f\rho_m}\right)^{1/3},
\label{eq:RofM}
\end{equation}
where $\rho_m\equiv\rho_m(0)$ is the present-day mean
matter density and $\gamma_f$ depends on the filter.
For a real-space top-hat,
\begin{equation}
\gamma_f=\frac{4\pi}{3},
\qquad
M=\frac{4\pi}{3}\rho_m R^3.
\label{eq:tophat_mass_assignment}
\end{equation}
This replaces the value $\gamma_f=6\pi^2$ associated
with the sharp-$k$ prescription adopted by
\citet{Loudas2022}.
The radius $R$ is the comoving Lagrangian smoothing
radius, distinct from the virial radius of the
collapsed halo.

Writing $P(k)$ for the present-day linear matter
power spectrum, the normalized mass variance is
\begin{equation}
\sigma_M^2
=
\frac{\sigma_8^2}{\alpha}
\int_0^\infty P(k)\,k^2\,W^2(kR)\,dk,
\label{eq:sigma_tophat}
\end{equation}
where
\begin{equation}
\alpha
\equiv
\int_0^\infty P(k)\,k^2\,W^2(kR_8)\,dk.
\label{eq:alpha_tophat}
\end{equation}
This normalization ensures that
$\sigma(R_8)=\sigma_8$.
The overall amplitude of $P(k)$ and the conventional
factor $1/(2\pi^2)$ cancel in the ratio of these
integrals.

Compared with \citet{Loudas2022}, we adopt a real-space
top-hat filter and its associated mass--radius relation,
consistent with the standard definition of $\sigma_8$.
We also use an updated source-redshift list, in which
some entries have been revised following verification.
These changes affect the predicted field contribution
to the expected number of millilenses.

\clearpage
\section{Poisson p-values for assumed detection counts}
\label{app:pvalues}
The optical-depth calculation assigns each source $i$ a millilensing
probability $p_i = 1-e^{-\tau_i}$, so the number of detected
millilenses in the sample formally follows a Poisson--binomial
distribution. Because all individual probabilities are small,
this is well approximated by a Poisson distribution with mean
$\lambda = N_{\rm exp}$ (Eq.~\ref{eq:nexp}), whose values for the full SMILE
sample, including both field and cluster terms, are listed in
Table~\ref{tab:B1}.

\begin{table}[ht]
\centering
\caption{Expected number of millilensing events for the full SMILE
sample (4968 sources), including both field and cluster terms,
used as the Poisson means in this appendix.}

\label{tab:B1}
\begin{tabular}{lc}
\hline\hline
Dark matter model & $N_{\rm exp}$ 
\\
\hline
CDM A & $1.56\times10^{-3}$ \\
CDM B & $2.27$ \\
SIDM core-collapsed & $11.99$ \\
\hline
\end{tabular}
\end{table}

For each hypothetical detection count $N_{\rm obs}$, we report
the Poisson tail probability in the direction of the departure
from the model mean $\lambda=N_{\rm exp}$. For a deficit
($N_{\rm obs}<\lambda$), this is the probability of observing
$N_{\rm obs}$ or fewer detections,
\begin{equation}
p_{N_{\rm obs}}
=
\sum_{k=0}^{N_{\rm obs}}
\frac{\lambda^k e^{-\lambda}}{k!},
\end{equation}
whereas for an excess ($N_{\rm obs}>\lambda$), it is the
probability of observing $N_{\rm obs}$ or more detections,
\begin{equation}
p_{N_{\rm obs}}
=
\sum_{k=N_{\rm obs}}^{\infty}
\frac{\lambda^k e^{-\lambda}}{k!}.
\end{equation}

Table~\ref{tab:B2} lists the resulting p-values for several
possible detection counts. A null result would be consistent with
both CDM models and would disfavour the core-collapsed SIDM
prescription, with $p_0\simeq6.2\times10^{-6}$. A single detection would already be in strong tension with CDM~A. Under CDM~B, the probability of ten or more detections is $1.3\times10^{-4}$, whereas ten detections are consistent with the core-collapsed SIDM prediction.

\begin{table}[ht]
\centering
\caption{Poisson $p$-values for selected detection counts
$N_{\rm obs}$ in the full SMILE sample. For each model, we report
$P(N\leq N_{\rm obs})$ when $N_{\rm obs}<N_{\rm exp}$ and
$P(N\geq N_{\rm obs})$ when $N_{\rm obs}>N_{\rm exp}$, using the
expected counts in Table~\ref{tab:B1}.}
\label{tab:B2}
\begin{tabular}{cccc}
\hline\hline
\rule{0pt}{2.5ex}
 & \multicolumn{3}{c}{$p$-values} \\[2pt]
 \hline\\[-8pt]
$N_{\rm obs}$ & CDM A & CDM B & SIDM core-collapsed \\
\hline\\[-8pt]
0  & $0.998$               & $0.10$               & $6.2\times10^{-6}$ \\
1  & $0.0016$             & $0.34$               & $8.0\times10^-5$ \\
2  & $1.2\times10^{-6}$   & $0.61$               & $5.3\times10^{-4}$ \\
5  & $7.6\times10^{-17}$ & $0.080$             & $0.020$ \\
10 & $2.3\times10^{-35}$ & $1.3\times10^{-4}$ & $0.35$  \\
12 & $4.2\times10^{-43}$ & $4.8\times10^{-6}$ & $0.54$  \\
\hline
\end{tabular}
\end{table}

\clearpage

\end{appendix}

\end{document}